\documentclass[]{aa}  

\usepackage{lineno}
\usepackage{graphicx}
\usepackage{txfonts}
\usepackage[utf8]{inputenc}
\usepackage{multirow}

\usepackage{upquote} 
\usepackage{listings}
\usepackage[dvipsnames]{xcolor}
\usepackage{url}
\usepackage{hyperref}
\hypersetup{
    colorlinks=true,
    linkcolor=blue,
    urlcolor=magenta,
    citecolor=blue
}

\usepackage{stackengine} 
\usepackage{soul}
\newcommand{\orcid}[1]{\protect\href{https://orcid.org/#1}{\protect\includegraphics[width=8pt]{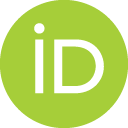}}}

\def\gaia{\textit{Gaia}\xspace}
\def\gdr4{\textit{Gaia}~DR4\xspace}
\def\g{$G$\xspace}
\def\bp{$G_{\rm BP}$\xspace}
\def\rp{$G_{\rm RP}$\xspace}
\def\bprp{\mbox{$G_{\rm BP}-G_{\rm RP}$}\xspace}

\def\grp{\mbox{$G-G_{\rm RP}$}\xspace}
\def\pv{\textit{p}-value\xspace}
\def\pvs{\textit{p}-values\xspace}

\titlerunning{\gaia~DR4: General variability detection} 

\begin{document} 

\title{\gaia Data Release 4}
\subtitle{General variability detection}

\author{Panagiotis~Gavras\orcid{0000-0002-4383-4836}\inst{\ref{inst-es-rhea}}\fnmsep\thanks{\email{Panagiotis.Gavras@ext.esa.int}}
\and
Lorenzo~Rimoldini\orcid{0000-0002-0306-585X}\inst{\ref{inst-ch-eco}}
\and
Nicholas~Chornay\orcid{0000-0002-8767-3907}\inst{\ref{inst-ch-eco}}
\and
Berry~Holl\orcid{0000-0001-6220-3266}\inst{\ref{inst-ch-eco},\ref{inst-ch-obs}}
\and
Krzysztof~Nienartowicz\orcid{0000-0001-5415-0547}\inst{\ref{inst-ch-sed}}
\and
Gr\'{e}gory~Jevardat~de~Fombelle\orcid{0000-0001-6166-8221}\inst{\ref{inst-ch-eco}} 
\and
Marc~Audard\orcid{0000-0003-4721-034X}\inst{\ref{inst-ch-obs}}
\and
Claude~Chaudet\orcid{0000-0003-2535-0202}\inst{\ref{inst-ch-eco}}
\and
Pedro Garcia-Lario\orcid{0000-0003-4039-8212}\inst{\ref{esac}}
\and
Nami Mowlawi\orcid{0000-0003-1578-6993}\inst{\ref{inst-ch-eco},\ref{inst-ch-obs}}
\and
Pablo Huijse\orcid{0000-0003-3541-1697}\inst{\ref{inst-KU},\ref{inst-mill}}
\and 
Isabelle~Lecoeur-Ta\"ibi\orcid{0000-0003-0029-8575}\inst{\ref{inst-ch-eco}}
\and
Dafydd~W.~Evans\orcid{0000-0002-6685-5998}\inst{\ref{inst-uk-ioa}}
\and
Laurent~Eyer\orcid{0000-0002-0182-8040}\inst{\ref{inst-ch-obs}}
}
\authorrunning{Gavras et al.}

\institute{Starion for European Space Agency (ESA), Camino bajo del Castillo, s/n, Urbanización Villafranca del Castillo, Villanueva de la Cañada, 28692 Madrid, Spain\label{inst-es-rhea}
\and
Department of Astronomy, University of Geneva, Chemin d'Ecogia 16, 1290 Versoix, Switzerland\label{inst-ch-eco}
\and
Department of Astronomy, University of Geneva, Chemin Pegasi 51, 1290 Versoix, Switzerland\label{inst-ch-obs}
\and 
Sednai Sàrl, Rue des Marbriers 4, 1204 Genève, Switzerland\label{inst-ch-sed}
\and
European Space Agency (ESA), European Space Astronomy Centre (ESAC), 
 Camino Bajo del Castillo s/n, Urb.\ Villafranca del Castillo, 28692 Villanueva de la Cañada, Spain \label{esac}
\and
Institute of Astronomy, KU Leuven, Celestijnenlaan 200D, B-3001 Leuven, Belgium\label{inst-KU}
\and
Millennium Institute of Astrophysics, Nuncio Monse\~nor Sotero Sanz 100, Of. 104, Providencia, Santiago, Chile\label{inst-mill}
\and
Institute of Astronomy, University of Cambridge, Madingley Road, Cambridge CB3~0HA, United Kingdom\label{inst-uk-ioa}
}

\date{Received 24 September 2026 / Accepted 24 November 2026}

  \abstract 
   {The variability processing pipeline of \gaia consists of various modules, each with a different scope. A general variability detection (GVD) module identifies variable sources regardless of their variability type. In this way, the processing time is reduced, as only qualified sources are processed by the downstream modules, and valuable statistics are also made available to the scientific community.}
   {This paper describes the methodology and results of GVD for photometric sources in \gdr4.} 
   {Several variability metrics, empirically adapted to \gaia data, leverage the characteristic features of different variability types. Given the low amplitude of most variable sources, brightness distribution parameters and their statistical combinations are designed to mitigate the false positive rate while maximising true variability detection. These metrics were used as input to two separate machine-learning classifiers and a variability probability was assigned to each processed source.}
   {The features of the classifiers and the corresponding posterior probabilities are published for $\sim$403 million sources, including genuine variable sources, possible variable sources, and sources dominated by spurious signals, which subsequent modules address separately.
   Variability probabilities are provided for about 2~billion sources. 
   The variability detection rate is analysed as a function of magnitude, sky location, and other parameters, to aid in its interpretation. These results are validated against a compilation of literature catalogues cross-matched with our source identifications, in order to assess the composition of each category and identify possible missed detections. }
  {}

\keywords{Catalogs -- Methods: data analysis; Methods: statistical -- Stars: variables: general}

\maketitle

\nolinenumbers

\section{Introduction\label{sec:introduction}}

The amplitudes and timescales of photometric variations in astronomical sources, whether single objects or unresolved systems, span a very wide range, reflecting the diversity of their underlying physical processes \citep[e.g. see][]{2019A&A...623A.110G}. Variability may have extrinsic and/or intrinsic origins: extrinsic variability arises from the observer's motion or geometry relative to the source (leading to eclipses, rotational modulation, microlensing events, and related phenomena), whereas intrinsic variability is driven by physical processes within the source that change its luminosity (such as pulsations, eruptions, and cataclysmic events). Combinations of different variability mechanisms are also observed, for instance in eclipsing binaries with pulsating components or in pulsating stars undergoing eruptions, such as R\,Coronae Borealis stars, among other cases.

Photometric variability is usually detected through repeated observations arranged in time series of photometric measurements, and analysed in terms of the significance of observed variations, which increases with a higher signal-to-noise ratio and larger numbers of observations. Each survey provides a different view of the variability, as its scientific goals determine the time sampling, photometric precision, sky coverage, and possible target selection.
Among surveys in the optical wavelengths, space-based missions such as Convection, Rotation and planetary Transits (CoRoT) space mission \citep{2006ESASP1306.....F,2009A&A...506..411A}, Kepler \citep{2010Sci...327..977B,2016RPPh...79c6901B}, and the Transiting Exoplanet Survey Satellite \citep{2015JATIS...1a4003R} have achieved very high photometric precision and time resolution. Recent and ongoing ground-based surveys that have discovered large numbers of variable objects include the Optical Gravitational Lensing Experiment \citep[OGLE; e.g.][]{2015AcA....65....1U}, the Zwicky Transient Facility \citep[ZTF;][]{2019PASP..131a8002B}, the Panoramic Survey Telescope and Rapid Response System \citep[Pan-STARRS1;][]{2016arXiv161205560C}, the Dark Energy Survey \citep[DES;][]{2016MNRAS.460.1270D}, the Catalina Real-Time Transient Survey \citep[CRTS;][]{2009ApJ...696..870D}, the Asteroid Terrestrial-impact Last Alert System \citep[ATLAS;][]{2018PASP..130f4505T}, and the All-Sky Automated Survey for SuperNovae \citep[ASAS-SN;][]{2017PASP..129j4502K}, with each probing variable objects across different regions of the sky with varying depths and cadence strategies.

In this article, we focus on variable sources detected by ESA's \gaia mission \citep{2016A&A...595A...1G}.
The astrometric CCDs aboard \gaia provide up to nine photometric measurements separated by 4.85~s during a single transit, followed by additional short measurement sequences a few hours later or, more commonly,  about a month afterwards \citep[see appendix~A in][]{2017arXiv170203295E}. 
This sampling pattern was repeated many times over the mission's 3827 days of science operations, from 25 July 2014 to 15 January 2025.  
The fourth \gaia Data Release (DR4) includes 66~months of observations, spanning the period from 25 July 2014, 10:30 UTC, to 20 January 2020, 22:00 UTC. 
Variability detection in DR4 relies on a dedicated GVD module, which analyses field-of-view (FoV) transit photometry, obtained by integrating all valid astrometric CCD measurements, for both Galactic and extragalactic sources. 
The GVD module provides a generic identification of variable sources irrespective of variability type.
Complementary methods designed to detect specific types of variability, such as solar-like stars, microlensing events, and short-timescale variations, are independent of the GVD module and are described in the corresponding papers \citep{DR4-DPACP-305,DR4-DPACP-251,DR4-DPACP-255}. 

The GVD method evolved across successive \gaia data releases in step with improvements in \gaia photometry. Machine-learning classifiers were employed throughout, although their inputs and training strategies changed from one release to the next. 
In the first data release (DR1), the variability analysis was restricted to the region around the South Ecliptic Pole \citep{2017arXiv170203295E}. The GVD classifier was trained to identify non-variable sources using the least variable objects from the OGLE-IV \gaia South Ecliptic Pole maps\footnote{\url{ftp://ftp.astrouw.edu.pl/ogle/ogle4/GSEP/maps/}} \citep{1992AcA....42..253U}. 
In DR2, variability processing extended to the entire sky, and non-variable sources were selected from an expanded set of literature cross-match catalogues \citep[listed in][]{2018A&A...618A..30H}. In addition, low-amplitude and other variables were distinguished from non-variable sources using a three-class classifier within a multi-stage classification scheme \citep{2019A&A...625A..97R}. 
For DR3, the definition of non-variable sources no longer primarily relied on literature cross-matches; instead, it was based on the 75~per~cent least variable sources within each 0.1~mag interval \citep{DR3-DPACP-162}. A classifier was nevertheless used to cover specific exceptions, in order not to exclude rare low-amplitude variability types. 

While cross-matching with the literature helped interpret \gaia constant sources in early data releases, its heterogeneity hampered approaches better suited to \gaia. Variability thresholds as a function of magnitude are commonly used, but they are likewise limited by the information captured by a given scatter metric.
Thus, in the present DR4, non-variable sources are identified from the \pvs of empirical distributions of variability statistics computed from \gaia observations.  
Additional features exploit the availability of quasi-simultaneous observations in different photometric bands, for example through colour time series and inter-band correlations.
Other metrics are sensitive to specific forms of variability, such as skewness, which is particularly useful for identifying eclipsing binaries and microlensing events, and the Abbe parameter \citep{abbe,vonNeumann1,vonNeumann2,vonNeumann3}, which depends on sampling and is sensitive to slowly varying sources given \gaia's sparse cadence. 
These statistics, together with additional parameters, are then used as input to a binary classifier for distinguishing variable and non-variable sources.

The variability modules that depend on the sources selected by GVD include general supervised classification, unsupervised representation learning, and related specific object studies. We refer the reader to the variability pipeline overview in fig.~1 of \citealt{DR4-DPACP-255} for more details.

This article is organised as follows. The input data are described in Sect.~\ref{sec:data}, the method is presented in Sect.~\ref{sec:method}, results are detailed in Sect.~\ref{sec:results}, and conclusions are drawn in Sect.~\ref{sec:conclusions}.
Sample queries for the \gaia archive\footnote{\url{https://gea.esac.esa.int/archive/}} are provided in Appendix~\ref{app:queries}, 
and \pv diagrams are presented in Appendix~\ref{app:plots}. 
\gdr4 tables and field names from the \gaia archive are shown in typewriter font, both in the supporting examples drawn from \gaia data and in the description of the results. Table names in the text are assumed to have the prefix \texttt{gaiadr4}.

\section{Data\label{sec:data}} 

The GVD module relies on the per-FoV and per-CCD epoch photometry in the \g\ band, together with the integrated \bp and \rp photometry \citep{DR4-DPACP-281}. 
To ensure a minimum accuracy of the statistical parameters used for variability detection, at least five clean observations in the \g-FoV photometry are required, after applying the transit filters and transformations described in sect.~15.2.3.2 of \citet{2026gdr4.reptE..15A}.
In particular, we highlight that the mean \g FoV transit flux was recomputed following the removal of additional per-CCD outliers \citep{DR4-DPACP-255} and uncertainties in \g (per-CCD and FoV), \bp, and \rp bands were renormalised \citep{DR4-DPACP-281}.

\begin{figure}
\centering
 \includegraphics[width=\hsize]{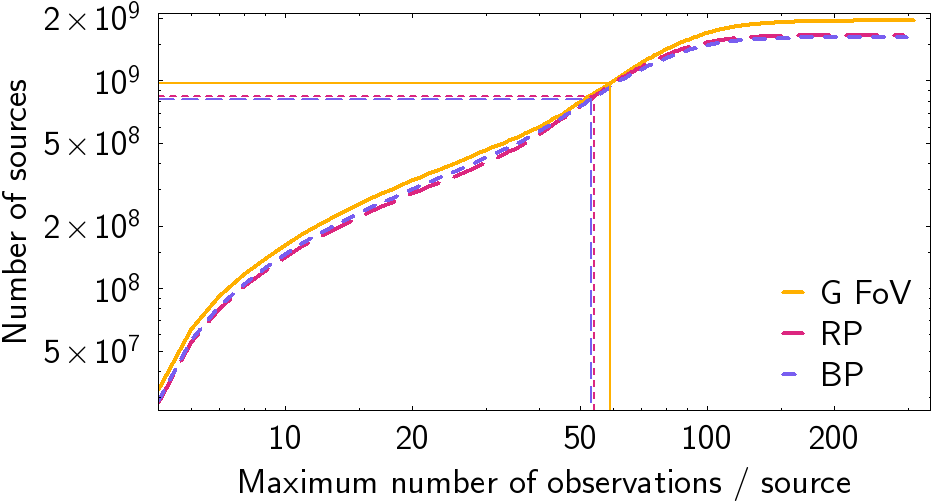}
 \caption{Cumulative distribution of the number of observations per source in the FoV \g, \bp, and \rp bands, for all \gdr4 sources with at least five~FoV transits in \g. Horizontal and vertical lines mark the median number of observations for each band, indicating the value corresponding to half of the sources.}
 \label{fig:cumul_nobs}
\end{figure}

Roughly two~billion sources with at least five \g-FoV observations were processed by the GVD module. Figure~\ref{fig:cumul_nobs} shows the cumulative distribution of \gdr4 FoV observations in the \g, \bp, and \rp bands, where 90~per~cent of the sources have more than eleven FoV transits in \g. 
The average number of FoV observations per source is 60.52. Individual time series contain between 5 and 310 FoV observations and span time intervals from 0.5 to 2005.5~d, with an average of 1784.8~d. 
The median \g-band magnitude of the processed sources ranges from 1.2 to 24.5~mag. The difference between the 95th and 5th percentiles of the \g-band time series ranges from 0.3~mmag to 11.6~mag.

Photometric Primary and Secondary sources \citep{DR4-DPACP-281} can present significantly different distributions. Primary sources are photometrically processed with the nominal pipeline, without the need for special treatment, resulting in overall better quality. 
Any source requiring special processing is defined as Secondary. Throughout the paper we refer to photometric Primary and Secondary sources, not to be confused with the astrometric Primary and Secondary sources \citep{2026dr4.reptE...4H}.

Although the time-series preprocessing mitigates many systematic effects and removes numerous spurious observations, residual artefacts may still be present in the data, including scan-angle-dependent signals \citep{2023A&A...674A..25H} that could induce spurious periodicity and variability. The latter was retained because of its differing impact on variability types and its role in galaxy classification. 
In particular, extended objects, or those with close neighbours or in crowded environments (especially when their genuine periods fall within the same range as the spurious ones), tend to be among the most affected sources, among which galaxies, long-period variables, eclipsing binaries, supernovae, young stellar objects, and stars with variability induced by magnetic activity. These artefacts can be identified through the Spearman correlations of the \g-band FoV photometry with (i)~the Image Parameter Determination (IPD) model \cite[see sect.~3.3.7 in][]{2026dr4.reptE...4H} and (ii)~the corrected flux excess factor \citep{DR4-DPACP-281}. Using the field names in the \texttt{gaiadr4.spurious\_signal} table,  these spurious signals are typically filtered out using upper thresholds between 0.5 and~0.8 for $\mid$\,\texttt{phot\_g\_corr\_ipd}\,$\mid$ and \texttt{phot\_g\_corr\_exf}, depending on the distribution of the particular class and the desired purity.

\section{Method\label{sec:method}}

The GVD module relies on a number of statistics used in machine-learning classification, including, in particular, the \pvs of various metrics (see Sect.~\ref{ssec:tests}), which are crucial for selecting non-variable sources from \gaia for training. Due to unaccounted systematic effects in photometry and a strong dependency on magnitude, it was not possible to use the theoretical \pvs distributions. Instead, \pvs were empirically derived from the distributions of statistical parameters in the \gaia data.

\begin{figure}
\centering
 \includegraphics[width=\hsize]{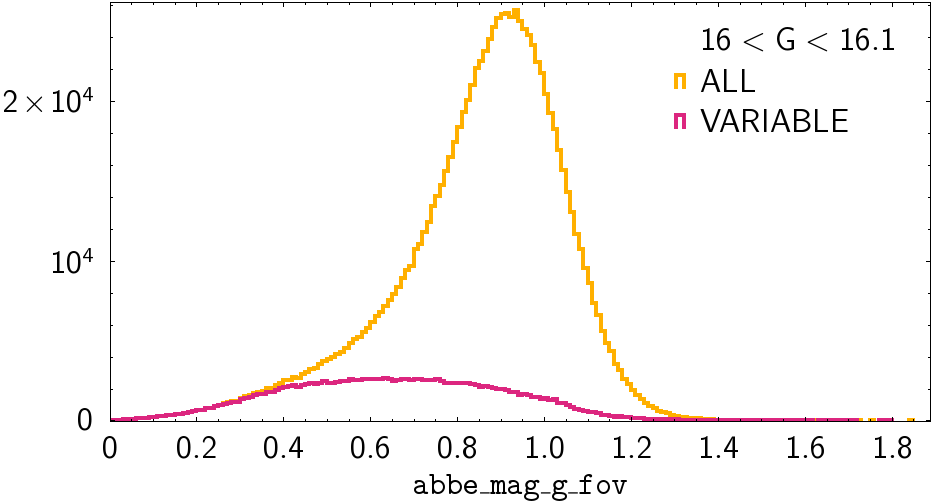}
 \caption{Distribution of Abbe values for 1 million randomly selected sources with $16.0 < G < 16.1$ FoV magnitudes, and their \texttt{VARIABLE} subsample.}
 \label{fig:tailXM}
\end{figure}

The proportion of sources detectable as variable in \gaia is expected to be relatively small, for example, below 20~per~cent, although more than the few per~cent estimated in early studies \citep{2000ASPC..203...71E}. Under this assumption, variable sources are expected to cause an excess at one or both extremes of the distributions of variability metrics, which may manifest as a change in the slope of the tails, or as long, flat tails.
Figure~\ref{fig:tailXM} shows the distribution of the \texttt{abbe\_mag\_g\_fov} variability metric for 1~million randomly selected sources within the range $16.0< G <16.1$~mag and covering the whole sky.
The distribution peaks at $\sim$0.9 and shows a clear excess of sources in the tails, most evident at small Abbe values. 

To fit distribution tails more generally and reduce the artificial discreteness introduced by binning the values of a given metric into a histogram, each distribution was fitted with a generic parametric function $a\exp\{-[|x-\mbox{mode}(x)|/b]^c\}$ (except for the Abbe distribution, where a linear function was sufficient; see Sect.~\ref{ssec:tests}), where $x$ denotes the metric value and $a,b,c$ are the positive parameters estimated from the fit. 
Since the mode lies between the two tails, the left and right tails were fitted separately, each using the mode as the starting or ending point of the fit.
The fits were designed to describe non-variable sources; thus, a fraction of the data at the extremes was excluded from each fit, so that the excess due to variable sources, and any trend breaks in the tails, would not bias the fit. This excluded fraction typically ranged between 8 and 16~per~cent of the data on each side, with the exact value confirmed through visual inspection.
A smaller fraction was excluded, as a conservative choice, in cases where 
there was not enough data for a good fit.

From these fitted models, cumulative distribution functions (hereafter CDFs) were derived for each magnitude bin and metric. These CDFs are empirical, in the sense that they are built directly from fits to the observed data, 
rather than assuming the data follow a known theoretical distribution of constant sources. The value of a source's (complementary) CDF at its metric value corresponds to its empirical \pv.

\begin{figure}
\centering
 \includegraphics[width=\hsize]{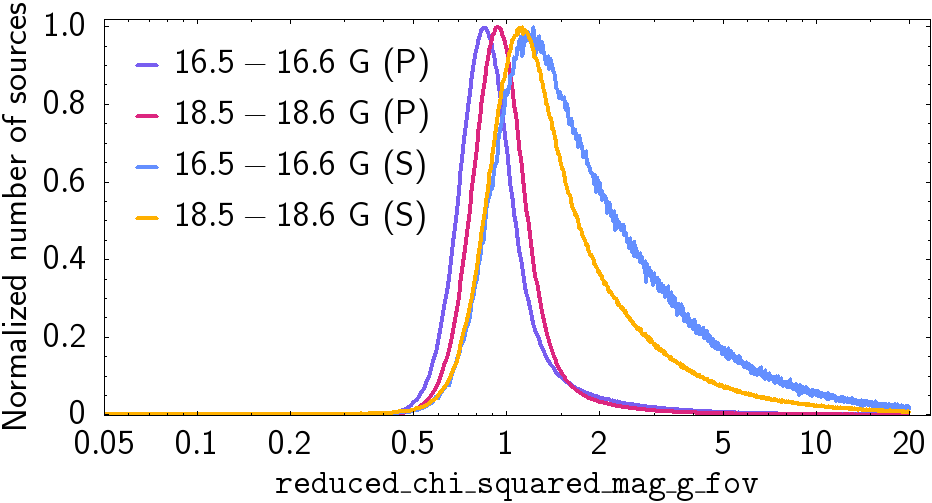}
 \caption{Distribution of \texttt{reduced\_chi\_squared\_mag\_g\_fov}, limited to values below 20, for primary (P) and secondary (S) sources across a sample of magnitude bins.
 }
 \label{fig:privVssec}
\end{figure}

\begin{figure}
\centering
 \includegraphics[width=\hsize]{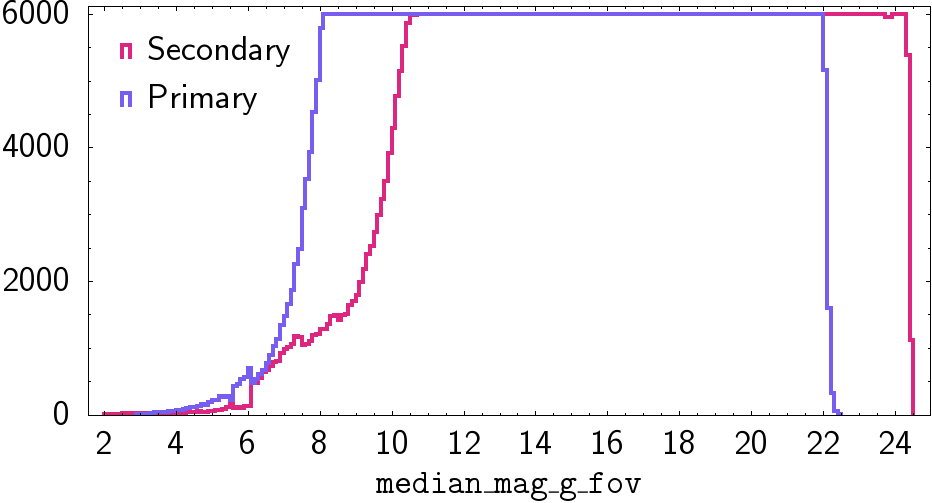}
 \caption{Distribution of the median \g-band FoV magnitude for P and S sources, in magnitude-representative samples with a quasi-uniform distribution of these medians, containing up to 6k~sources per 0.1~mag bin (referred to as 6k~catalogues in the text). }
 \label{fig:magdistprivVssec}
\end{figure}

The dependence of statistical parameters on magnitude was mitigated by considering their distributions in 0.1~mag bins of the \g-band FoV photometry (for single-band metrics) and of the \bp and \rp bands (for two-band metrics), for both Primary and Secondary sources.
The difference between Primary and Secondary sources in various magnitude ranges is illustrated in the distribution of reduced chi-squared values (\texttt{reduced\_chi\_squared\_mag\_g\_fov} in table \texttt{vari\_summary}) in Fig.~\ref{fig:privVssec}.
Two large samples (hereafter referred to as 6k~catalogues) were created for Primary and Secondary sources, serving as representative prototypes for fitting the selected metrics in each magnitude bin. Sources in the 6k~catalogues were randomly selected to cover the whole sky, with the distribution of median \g magnitudes chosen to be quasi-uniform, containing up to 6000~sources per 0.1~magnitude bin. This was not always possible at the extremes of the magnitude distribution, where the maximum number of sources per bin was smaller (see Fig.~\ref{fig:magdistprivVssec}). 

\begin{figure*}
    \centering

    \begin{minipage}[t]{0.49\textwidth}
        \centering
        \includegraphics[width=\textwidth]{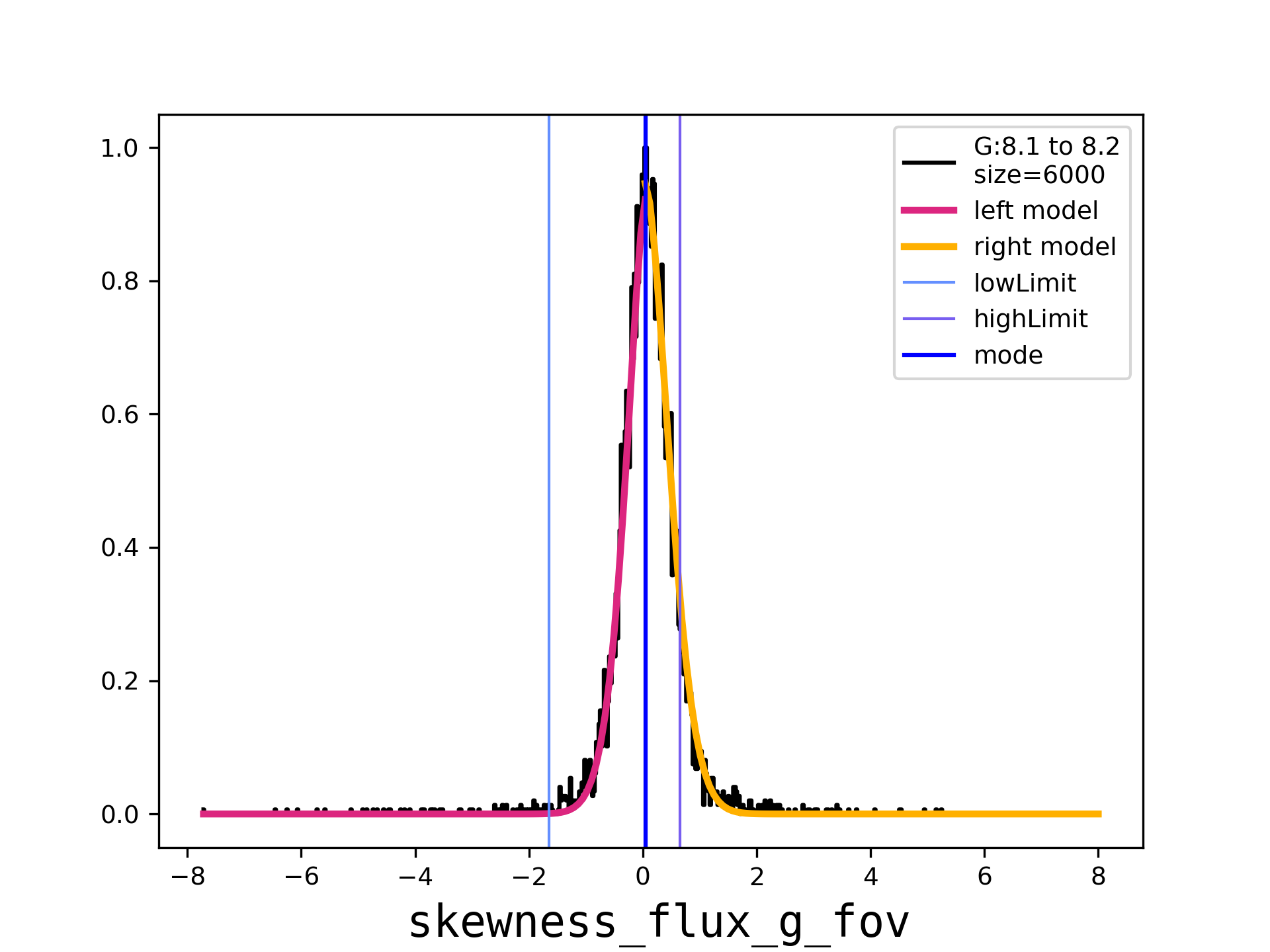}
       (a)
    \end{minipage}
    \hfill
    \begin{minipage}[t]{0.49\textwidth}
        \centering
        \includegraphics[width=\textwidth]{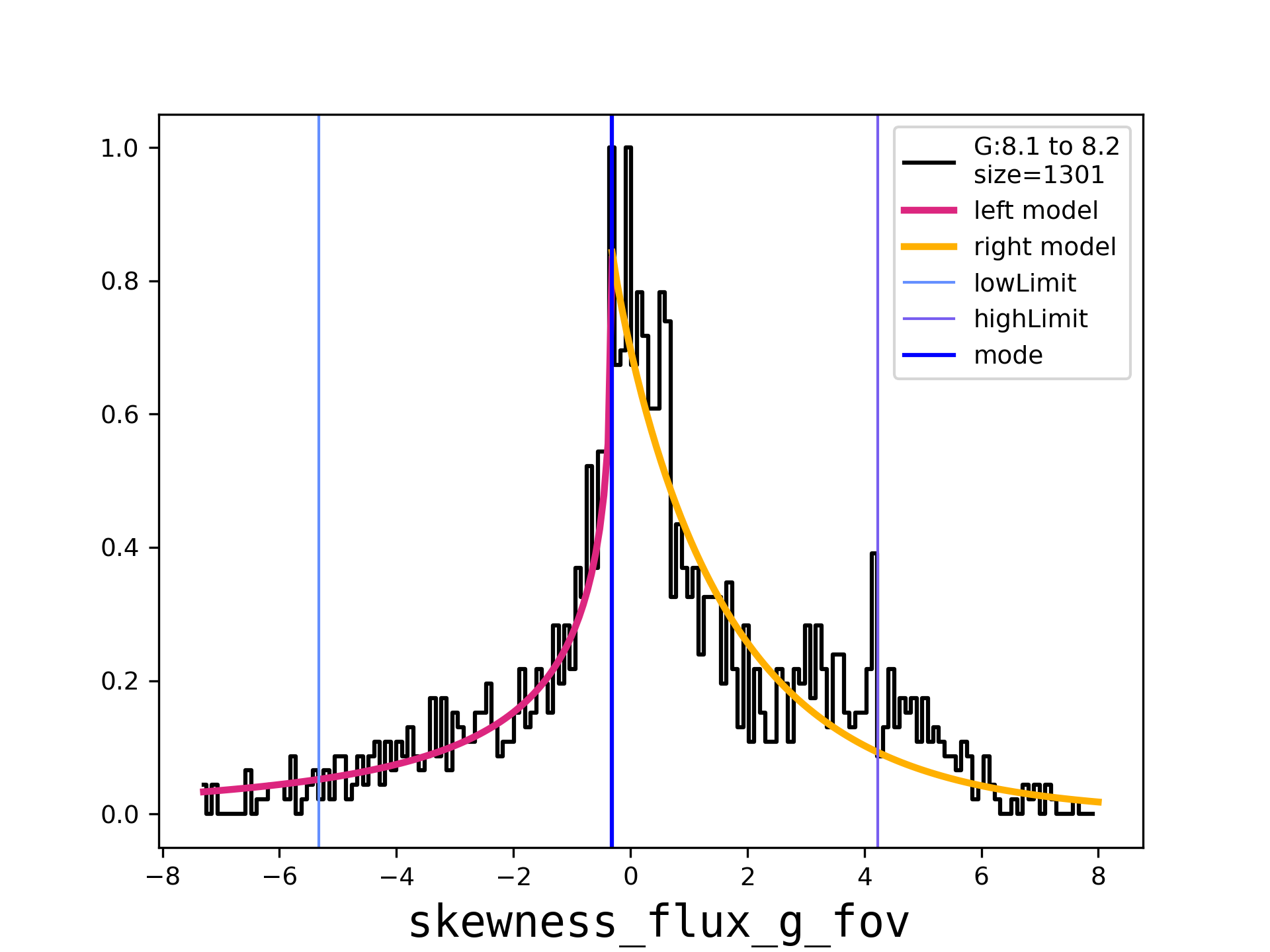}
       (b)
    \end{minipage}

    \caption{
                Fit of the flux skewness for P (a) and S (b) sources, with a much smaller sample of S sources, for $8.1 < G < 8.2 $~mag, from the 6k~catalogues. The broader distribution for Secondary sources and the smaller secondary peak on the right side require different lower/upper thresholds to fit the data.
    }
    \label{fig:skewFlx}
\end{figure*}

For each magnitude bin, we fitted separate models to the left and right of the distribution's mode, after trimming the tails as described above. At the bright and faint ends of the magnitude distribution, where the number of representative sources was significantly lower, several bins were merged to obtain a larger sample and achieve a good fit. 
In some cases, the distribution showed unexpected artefacts, often towards the extremes of the magnitude range, 
resulting in a poor fit.  Figure~\ref{fig:skewFlx} shows the fits for Primary (a) and Secondary (b) sources in the 6k~catalogues over the same magnitude range for \texttt{skewness\_flux\_g\_fov}, illustrating the resulting difference in fit quality. 
In particular, the number of Secondary sources is much smaller than that of Primary sources, as seen from the magnitude distribution in Fig.~\ref{fig:magdistprivVssec}, leading to a noisier distribution of \texttt{skewness\_flux\_g\_fov} for Secondary sources, which is also broader and features a secondary peak. 
The spread of the distribution leads to very different thresholds being used for the fits: the larger number of sources in the heavy left tail pushes the lower threshold (lowLimit) to smaller values and the upper threshold (highLimit) beyond the second peak (as it is not accounted for by the model).
Subsequently, the \pvs listed in Sect.~\ref{ssec:tests} are computed from the resulting functions, which were fitted to the empirical distributions after excluding their outermost extremes in the tails.

We applied the resulting fits of the empirical distributions to the 6k~catalogues to verify that the \pv distributions behaved as expected. Most magnitude bins, as well as the overall distribution, followed the expected shape, 
except for a small number of statistics and magnitude bins where the fit was poor. Even so, the per-bin \pv distributions worked complementarily: combined, they produced the expected overall shape, namely the flat distribution of non-variable sources and the peak near zero due to variable sources. However, a few statistics, such as the left-tailed kurtosis and the \bprp outlier median, had to be dropped for Secondary sources, because of the low quality of the overall fit. 

\begin{figure*}
    \centering
    \begin{minipage}[t]{0.45\textwidth}
        \centering
        \includegraphics[width=\textwidth]{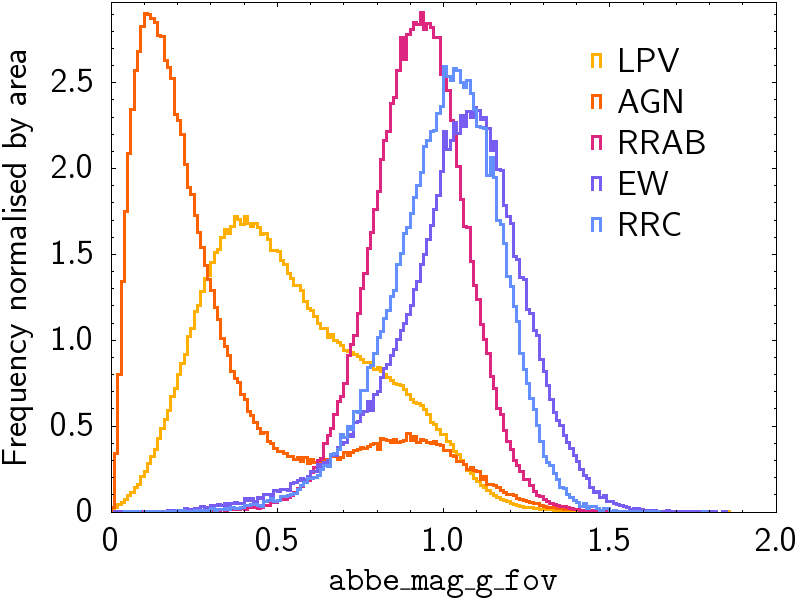}
       (a)
    \end{minipage}
    \hfill
    \begin{minipage}[t]{0.45\textwidth}
        \centering
        \includegraphics[width=\textwidth]{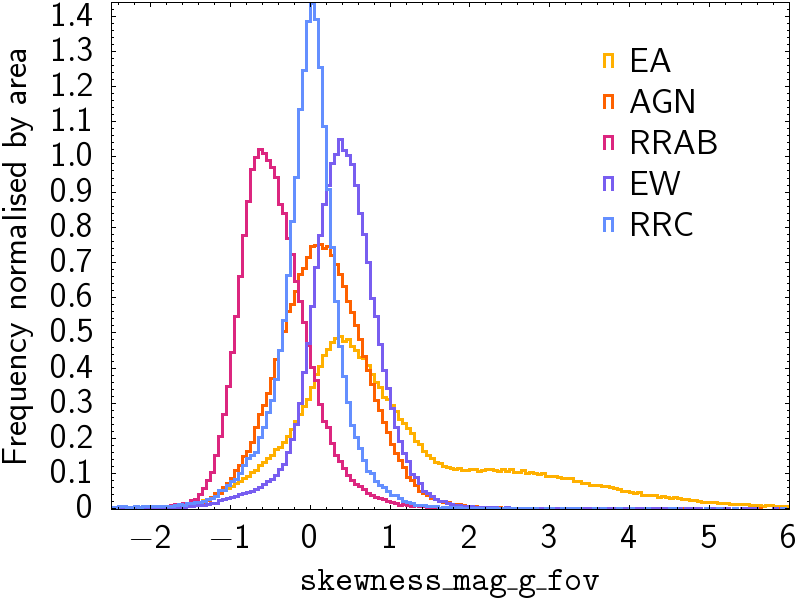}
       (b)
    \end{minipage}
    \caption{
         Density distribution of Abbe (a) and skewness (b) values using sources cross-matched with literature classifications, for a selection of variability types: long period variables (LPV), active galactic nuclei (AGN), ab-type RR Lyrae stars (RRAB)}, c-type RR Lyrae stars (RRC), and W Ursae Majoris-type eclipsing binaries (EW).
    
    \label{fig:perVT}
\end{figure*}

Multiple metrics were tested: variable sources might be identified in one tail of the parameter distribution (i.e. right-tailed, such as the reduced chi-squared, where larger variability corresponds to larger parameter 
values), or in both tails of the distribution (i.e. two-tailed, as with skewness, where eclipses and eruptions occupy opposite tails). Since two-tailed tests capture different types of variability at each end, their 
\pv distributions were created independently on each side, split at the value corresponding to the mode of the distribution.
Figure~\ref{fig:perVT} presents the distributions of Abbe and skewness values for a selection of variability types, illustrating how these types separate between the left and right sides of each metric's distribution. 
For this reason, we use two features for metrics such as Abbe, skewness, and kurtosis. For a given source, only the \pv corresponding to its relevant side (left or right) was populated. 

\subsection{P-values \label{ssec:tests}}

\begin{figure}
\centering
\includegraphics[width=\hsize]{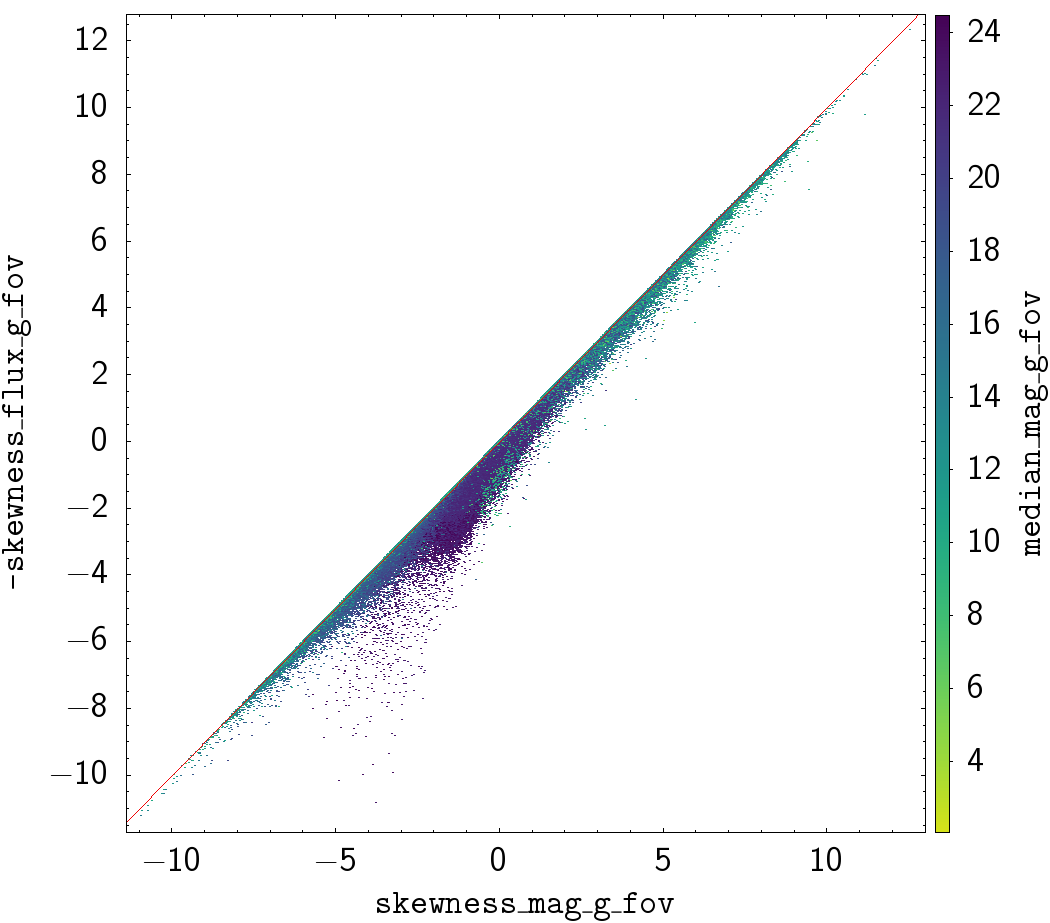}
 \caption{Comparison of skewness computed with magnitude (abscissa) vs flux (ordinate) FoV transits in the \g~band, for about 2~million sources in a 6k~catalogue that included both P and S sources, colour-coded by the median magnitude. The diagonal line indicates equality (with opposite sign). Positive and negative skewness values computed in flux are more and less discriminative, respectively, than their counterparts computed in magnitude.}
 \label{fig:skewness-mag-flux}
\end{figure}

The following \pvs were calculated and published in table \texttt{vari\_gvd\_classifier\_feature}:
\begin{enumerate}
\item \texttt{reduced\_chi\_squared\_mag\_g\_fov\_pval}: the right-tailed \pv of the reduced chi-squared using FoV transit magnitudes in the \g band, where the squared deviations were computed with respect to the unweighted mean (as weighting by squared uncertainties biases the mean of variable sources);
\item \texttt{stetson\_mag\_g\_fov\_pval}: the right-tailed \pv of the single-band Stetson index \citep{1996PASP..108..851S} using FoV transit magnitudes in the \g band, pairing measurements within 0.1 days;
\item \texttt{stetson\_mag\_bp\_rp\_pval}: the right-tailed \pv of the two-band Stetson index \citep{1996PASP..108..851S}, pairing measurements in the \bp and \rp bands within 0.01\,days (within the same FoV transit);
\item\label{outlier_pval} \texttt{outlier\_median\_g\_fov\_pval}: the right-tailed \pv of the outlier median, defined as the greatest absolute deviation from the median normalised by the uncertainty of the transit corresponding to the maximum absolute deviation, using FoV transit magnitudes in the \g band;
\item \texttt{\small outlier\_median\_bp\_rp\_pval}, \texttt{\small outlier\_median\_g\_rp\_pval}: the same as item~\ref{outlier_pval} but calculated from the FoV~transit magnitudes of \bprp and \grp colour time series (where the colour is computed within the same FoV transit);
\item \texttt{iqr\_mag\_g\_fov\_pval}: the right-tailed \pv of the interquartile range using FoV transit magnitudes in the \g band; it is not only robust against outliers, but also sensitive to different signal shapes with the same amplitude (provided the signal is not significantly skewed, for example based on outliers such as Algol-type eclipses and microlensing events); 
\item \texttt{spearman\_bp\_rp\_pval}: the right-tailed \pv of the Spearman correlation between the \bp and \rp magnitudes;
\item\label{abbe_pval} \texttt{abbe\_mag\_g\_fov\_left\_pval}: the left-tailed \pv of the Abbe value using FoV transit magnitudes in the \g band;
\item \texttt{abbe\_mag\_g\_fov\_right\_pval}: the same as item~\ref{abbe_pval} but right-tailed \pv;
\item\label{skewness_pval} \texttt{skewness\_mag\_g\_fov\_left\_pval}: the left-tailed \pv of the sample-size unbiased unweighted skewness moment of FoV transit magnitudes in the \g~band, standardised by their sample-size unbiased unweighted variance;
\item \texttt{skewness\_mag\_g\_fov\_right\_pval}: the same as item~\ref{skewness_pval} but right-tailed \pv;
\item \texttt{skewness\_flux\_g\_fov\_left\_pval}: the same as item~\ref{skewness_pval} but computed in flux, in order to boost the value of the positive skewness in flux with respect to the (negative) counterpart computed in magnitude, as shown in Fig.~\ref{fig:skewness-mag-flux};
\item\label{kurtosis_pval} \texttt{kurtosis\_mag\_g\_fov\_left\_pval}: the left-tailed \pv of the sample-size unbiased unweighted kurtosis cumulant of FoV transit magnitudes in the \g~band, standardised by their sample-size unbiased unweighted variance;
\item \texttt{kurtosis\_mag\_g\_fov\_right\_pval}: the same as item~\ref{kurtosis_pval} but right-tailed \pv.
\end{enumerate}

While some parameters simply depend on the variation amplitude (such as the reduced chi-squared and Stetson's variability index), others are sensitive to the shape of the variability signal (such as Abbe, skewness, kurtosis, and IQR), making it possible to identify true variable sources even at low amplitudes (such as planetary transits). Thus, the \pvs of different statistics provide complementary information and different types of variability are identified by different sets of statistics.

We validated the method and its results using various test datasets. We produced \pv distributions for known variable sources from our cross-match catalogue \citep[][\gdr4 version of the CDS\footnote{Centre de Données astronomiques de Strasbourg, \url{https://cds.unistra.fr/}} data, 2026]{DR3-DPACP-177} and for various random samples of \gaia sources. In all cases, the distributions had the expected shape, and the known variable stars -- depending on their variability type and the metric used -- had \pvs concentrated close to zero.

\subsection{Training set\label{ssec:training}}

As discussed in previous sections, Primary and Secondary sources can have substantially different statistical properties, in particular with regard to noise. To avoid over-predicting variability among Secondary sources (due to the more accurate metrics of Primary sources) and losing true variable Primary 
sources (due to the influence of noisier metrics from Secondary sources), the two types of sources were processed separately, using two independent classifiers, each with its own set of training sources and features.

Variable sources were sampled from the training set prepared for supervised classification \citep{DR4-DPACP-258}, so that all relevant classes were  included. 
Source counts per class greater than 1000 were damped using a power law with an exponent of about 0.8 for Primary sources and 0.9 for Secondary sources, resulting in about 120~thousand variable sources for each source type (including galaxies).

To represent all magnitudes, non-variable sources were selected from the 6k~catalogues, after excluding sources already present in the variable set prepared for training.
The selection was designed to provide sources across the full range of \pvs, from 0 to 1, for each of the variability metrics listed in Sect.~\ref{ssec:tests}.
The \pv distribution was flattened by randomly excluding sources from \pv bins with counts exceeding the median count, until each such bin contained the median number of sources.
This procedure was applied iteratively across the different \pvs, using the same set of sources throughout. Residual fluctuations, particularly in the first and last bins, were reduced where possible, given that the interdependent distributions prevented perfectly flat distributions.
To prevent biases arising from an artificial brightness distribution of non-variable sources (e.g., an excess of non-variable relative to variable sources at the bright end, or the opposite trend at the faint end, contrary to expectations), the \g-band magnitude distribution of non-variable sources was matched to that of variable sources.
In total, the GVD training sets comprise about 244~thousand variable and non-variable sources for Primary and 253~thousand for Secondary sources. 

\subsubsection{Classification features\label{app:features}}

The features characterising variable and non-variable sources in the GVD classifier training set were selected from a larger set through a combination of automated backward selection based on XGBoost (see Sect.~\ref{ssec:classifier}) and manual curation, so that the models do not over-fit the data while preserving their overall performance.
The union of features used by both classifiers (for Primary and Secondary sources) is also available in the table \texttt{vari\_gvd\_classifier\_feature} and includes the following:

\begin{enumerate}
\item the \pvs defined in Sect.~\ref{ssec:tests}, which are more accurate than the original metrics as their dependence on magnitude is taken into account;
\item \texttt{median\_mag\_g\_fov}: 
the \g-band FoV unweighted median magnitude;
\item \texttt{median\_mag\_rp}: 
the \rp-band FoV unweighted median magnitude;

\item \texttt{median\_mag\_bp\_minus\_rp}: 
the  possibly reddened colour index \bprp derived by their median magnitudes;
\item \texttt{std\_dev\_mag\_bp\_over\_rp}: the ratio of the standard deviation in magnitude of FoV transits in the \bp band to that in the \rp band;
\item \texttt{pearson\_bp\_rp}: the Pearson correlation coefficient between the \bp and \rp FoV transit magnitudes;
\item \texttt{log\_range\_mag\_g\_fov}: the decadic logarithm of the range of \g-band FoV transit magnitudes; 
\item \texttt{log\_std\_dev\_mag\_g\_ccd}: the decadic logarithm of the standard deviation of \g-band per-CCD magnitudes;
\item \texttt{log\_std\_dev\_mag\_g\_fov}: the decadic logarithm of the standard deviation of \g-band FoV transit magnitudes;
\item\label{feature:qso} \texttt{log\_qso\_var}: the decadic logarithm of the reduced chi-squared for a parametrised quasar variance model \citep{2011AJ....141...93B}, adapted with parameters specific to \gdr4 \citep{DR4-DPACP-267};
\item\label{feature:nonqso}\texttt{non\_qso\_prob}: the non-quasar variability metric from \citet{2011AJ....141...93B}, adapted to the \gaia data;
\item\texttt{spearman\_ipd\_g}: the Spearman correlation coefficient between the \g-band epoch photometry and the model of the Image Parameter Determination \citep{2023A&A...674A..25H};
\item\texttt{abbe\_folded\_mag\_g\_fov}: the Abbe value of the \g-band FoV transit magnitudes folded with the most significant period identified within the frequency range 0.0004--25~$d^{-1}$.
\end{enumerate}

Table~\textcolor{red}{15.2} in the \gdr4 documentation \citep{2026gdr4.reptE..15A} presents the features used in each classifier. In total, 23 features were used in the Primary-source classifier and 19 in the Secondary-source one. 

\subsection{Classifiers\label{ssec:classifier}}

We used eXtreme Gradient Boosting \citep[XGBoost;][]{Chen:2016:XST:2939672.2939785}, one of the gradient boosting ensemble-learning algorithms known for its power and efficiency, and trained two classifiers on the H2O platform \citep{h2o_platform}. 
Manual hyperparameter tuning was performed using the H2O grid search function on a Cartesian grid.
The training metrics of the classifiers confirm the higher quality of Primary sources. The Primary-source classifier had an overall contamination rate of 0.60~per~cent, while the Secondary-source classifier had 3.05~per~cent. The F1-score is 0.994 for Primary variables and 0.968 for Secondary 
variables. The confusion matrices for both classifiers can be found in table~\textcolor{red}{15.1} of \citet{2026gdr4.reptE..15A}.

\section{Results\label{sec:results}}
The GVD results are published in the \gaia archive in the following DR4 tables:
\begin{enumerate}
    \item \texttt{all\_source\_flags} contains two fields, (a) and (b) below, with the same names as the corresponding fields in \texttt{gaia\_source}, but since \texttt{gaia\_source} is a subset of eligible sources in \texttt{all\_source\_flags}, its source counts are given in parentheses:
    \begin{enumerate}
        \item \texttt{phot\_variable\_score}: 
        the uncalibrated posterior probability output by the GVD classifier (Primary or Secondary, as appropriate for the source), available for 1952 (1933) million sources;
        \item \texttt{phot\_variable\_flag}: a flag with the following labels:
        \begin{enumerate}
          \item \texttt{VARIABLE}: 291 (281) million sources, comprising those with \texttt{phot\_variable\_score} $\geq 0.5$, plus 12.96 (12.91) million sources flagged as variable by Special Variability Detection (SVD) modules with lower scores \citep[see sect.~\textcolor{red}{15.2} in][]{2026gdr4.reptE..15A}; 
          \item \texttt{POSSIBLE}: 112 (111) million sources with $0.045 \leq$ \texttt{phot\_variable\_score} $< 0.5$;  
          \item \texttt{NON\_VARIABLE}: 1549 (1542) million sources with \texttt{phot\_variable\_score} $< 0.045$;
          \item \texttt{NOT\_AVAILABLE}: 841 (67) million sources with fewer than 5 clean FoV transits in the \g band (not processed by GVD);
        \end{enumerate}
    \end{enumerate}
    \item \texttt{vari\_gvd\_classifier\_feature} contains the features used by the two classifiers (for Primary and Secondary sources) for the 403 million sources flagged as \texttt{VARIABLE} or \texttt{POSSIBLE}, along with the following two additional fields:
    \begin{enumerate}
        \item \texttt{is\_primary}: a flag identifying the source type and thus the applicable features \citep[see table~\textcolor{red}{15.2} in][]{2026gdr4.reptE..15A};
        \item \texttt{gvd\_probability}: same as \texttt{phot\_variable\_score}, but limited to sources flagged as \texttt{VARIABLE} or \texttt{POSSIBLE} (repeated here for convenience, to avoid queries joining two large tables).
    \end{enumerate}
\end{enumerate}

\begin{figure}
\centering
\includegraphics[width=\hsize]{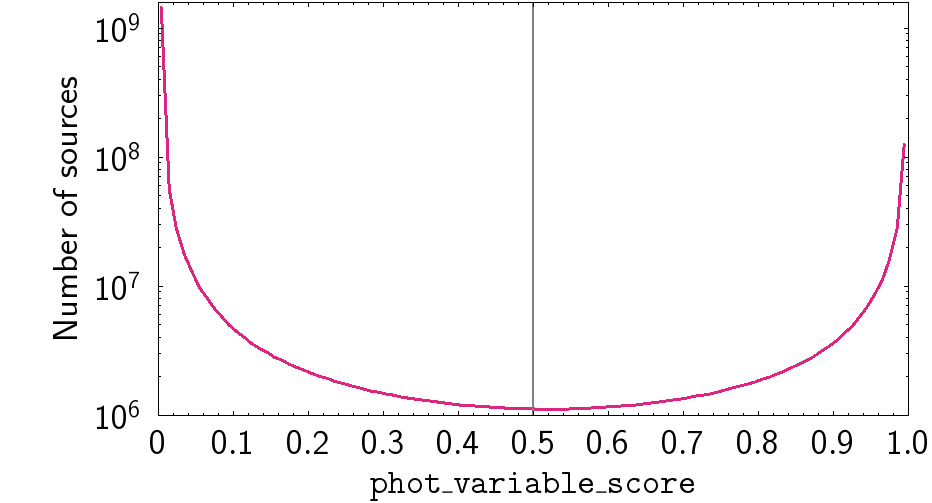}
 \caption{Distribution of the GVD uncalibrated posterior probability \texttt{phot\_variable\_score} for about 2~billion sources, using score bins of 0.01. The vertical line corresponds to the threshold of a source being automatically tagged as \texttt{VARIABLE} in \texttt{phot\_variable\_flag}. 
 }
 \label{fig:gvd_proba}
\end{figure}

Figure~\ref{fig:gvd_proba} presents the distribution of the values of \texttt{phot\_variable\_score}, where the vertical line at 0.5 marks the threshold for sources automatically tagged as \texttt{VARIABLE} (before the inclusion of SVD sources with lower scores). These sources make up about 15~per~cent of the $\sim$2~billion sources processed by GVD.

On average, sources in the results have 53.4~FoV observations (ranging from 5 to 310) and a time span of 1749.1~d (ranging from 0.5 to 2005.4~d), with median \g-band magnitudes ranging from 1.2 to~24.4. Considering, for each source, the 5th-to-95th percentile (trimmed) range of \g-band magnitudes, the smallest and largest such ranges found across the sample are 1~mmag and 11.6~mag, respectively (see query~\ref{lst:avg} in Appendix~\ref{app:queries}). For \texttt{VARIABLE} sources alone, the average number of FoV observations and time span become 55.2 and 1754.5~d, respectively, while the minimum and maximum values for median magnitude and trimmed range remain unchanged.

The distributions of \pvs and other features for the processed sources are illustrated in Figs.~\ref{fig:app:plots}--\ref{fig:app:plots_3}. These plots show the distributions for all sources, split into Primary and Secondary sources where applicable.
The \pv distributions generally follow the expected shape, with a peak at 0 and a flat distribution afterward. Some also show a small peak close to 1. This is usually seen for extremely low values in right-tailed features not covered by the training 6k~catalogues, or for sources with a small number of observations, leading to low-accuracy statistics.

\begin{figure*}
\centering
\includegraphics[angle=0,width=0.8\textwidth]{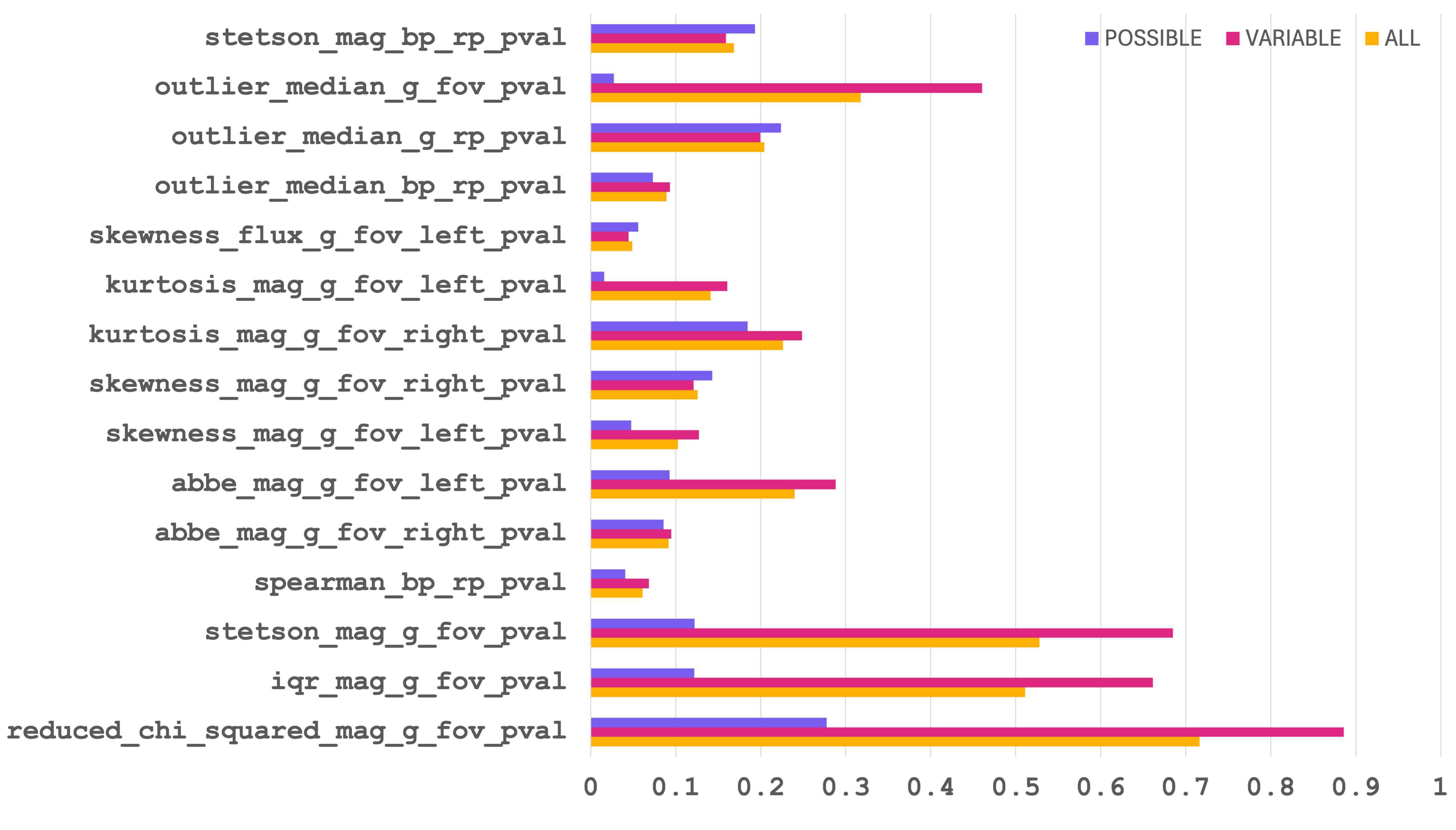}
 \caption{Fraction of sources with \pv~$<0.01$ within each of three categories: \texttt{POSSIBLE}, \texttt{VARIABLE}, and all sources (\texttt{POSSIBLE} or \texttt{VARIABLE}) for which that \pv type is defined. Both Primary and Secondary sources are included in their observed proportions.}
 \label{fig:gvd_detPerPval}
\end{figure*}

Figure~\ref{fig:gvd_detPerPval} shows, for each \pv type, the fraction of sources with \pv~$<0.01$ within each of three categories: \texttt{VARIABLE}, \texttt{POSSIBLE}, and all sources (\texttt{VARIABLE} or \texttt{POSSIBLE}) for which that \pv type is defined.
The \pvs from scatter-based features, such as \texttt{reduced\_chi\_squared\_mag\_g\_fov}, \texttt{iqr\_mag\_g\_fov}, and \texttt{outlier\_median\_mag\_g\_fov}, appear to be the most significant in the \texttt{VARIABLE} category. This reflects not only the training set derived from the literature, but also the demographics of variability types. Sources with larger scatter are the most common in the literature, as they are the easiest targets for detecting variability. In GVD, however, we benefit from the other features to identify variability across various types, which are further classified downstream in the \gaia variability pipeline \citep[see][]{DR4-DPACP-258}.

\subsection{Periodic variables\label{sssec:periodic}}
\begin{figure}
\centering
 \includegraphics[width=\hsize]{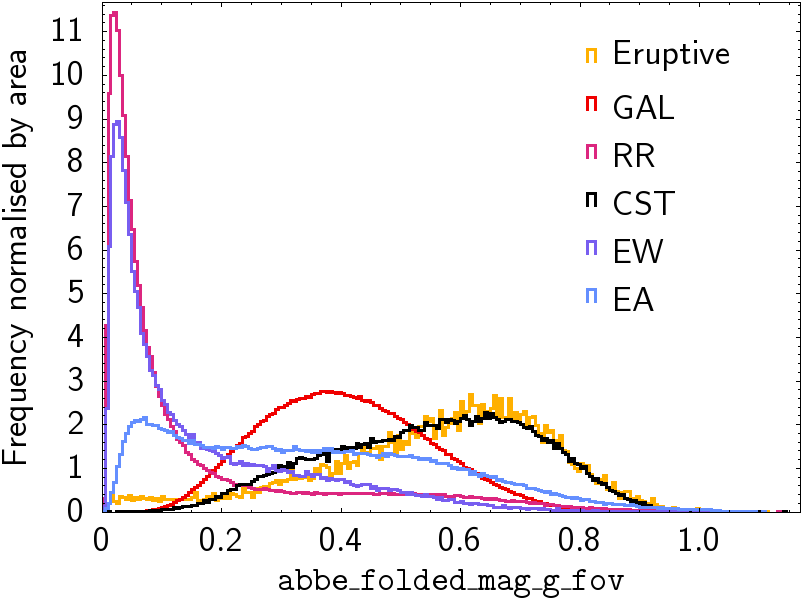}
 \caption{Area-normalised distributions of \texttt{abbe\_folded\_mag\_g\_fov} values for various periodic and non-periodic sources from the cross-match catalogue: RR~Lyrae stars (RR), Algol-type (EA), and W~Ursae Majoris (EW) eclipsing binaries, galaxies (GAL), constant sources (CST), and eruptive variables of five different types -- S~Doradus (SDOR), FU~Orionis (FUOR), supernovae (SN), $\gamma$~Cassiopeiae (GCAS), and irregular (I) variables.}
 \label{fig:periodic}
\end{figure}

Periodic variable sources can also be detected via their periodicity. 
Figure~\ref{fig:periodic} shows the area-normalised distribution of \texttt{abbe\_folded\_mag\_g\_fov} for a few variability types, as defined in the cross-match catalogue \citep[][\gdr4 version of the CDS data, 2026]{DR3-DPACP-177}.
The \texttt{abbe\_folded\_mag\_g\_fov} feature measures the smoothness of the folded time series, where lower values correspond to smoother light curves, assuming the period used for folding is correct.
In this plot, the periodic types RR (all RR~Lyrae types) and W~Ursae Majoris (EW) eclipsing binaries occupy the low-value end, below 0.1, since their well-defined periods produce a smooth folded time series. Algol-type (EA) eclipsing binaries, on the other hand, span from low to high values. 
The smoothness of the light curve, and thus the value of \texttt{abbe\_folded\_mag\_g\_fov}, for EA time series depends on the number of points within the eclipse phase (the fewer points in eclipse, the larger the folded Abbe value).
All three types have tails extending to larger values, which could be due to incorrect cross-matching, poor time-series quality, or an inaccurate period.

\subsection{Non-periodic variables\label{sssec:nonperiodic}}
The various statistics used in GVD also provide ways to identify non-periodic variables. 
They can be used individually or in combination with other metrics.
Figures~\ref{fig:perVT}a and~\ref{fig:periodic} have already shown the distributions of \texttt{abbe\_mag\_g\_fov} and \texttt{abbe\_folded\_mag\_g\_fov}, respectively, for a sample of non-periodic variables (AGN, GALAXY, and a set of eruptive stars), in addition to constant objects.
In Fig.~\ref{fig:perVT}, despite the stochastic nature of AGN variations, they generally vary on long timescales, leading to recognisable light-curve patterns characterised by low Abbe values. For similar reasons, even periodic stars like Long Period Variables (LPVs) do not need to be folded to exhibit smooth light curves. While longer periods and a higher number of measurements lead to smaller Abbe values, fewer measurements, multi-periodicity, semi-regular behaviour, and small amplitudes tend to produce larger Abbe values. 

The eruptive types shown in Fig.~\ref{fig:periodic} include a few different classes: S~Doradus (SDOR), FU~Orionis (FUOR), supernovae (SN), $\gamma$~Cassiopeiae (GCAS), and irregular (I) variables. These are generally not periodic (although they can be recurrent), so any periodicity detected is typically insignificant or spurious, which leads to larger \texttt{abbe\_folded\_mag\_g\_fov} values. As expected, these sources show a distribution similar to that of constant (CST) sources.

\begin{figure}
\centering
 \includegraphics[width=\hsize]{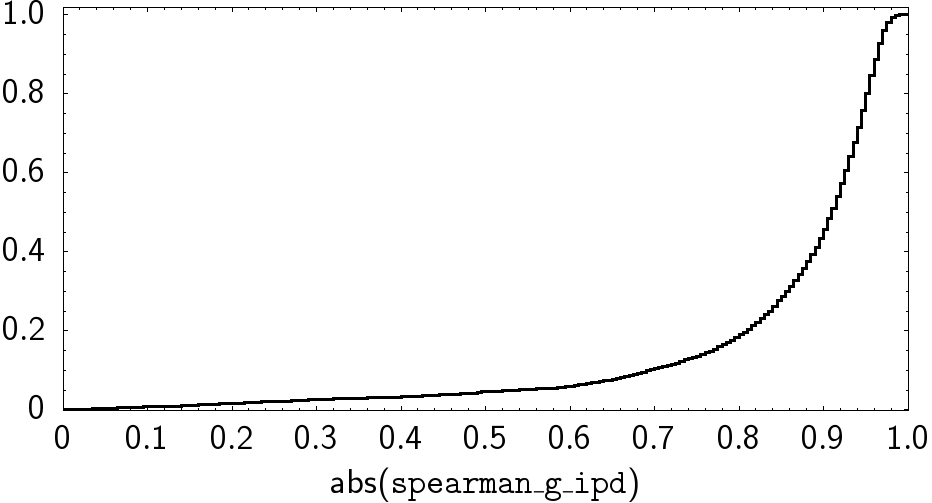}
 \caption{Normalised cumulative  distribution of the absolute value of \texttt{spearman\_g\_ipd} for galaxies identified by a supervised classification \citep{DR4-DPACP-258}. }
 \label{fig:galaxiesipd}
\end{figure}

Galaxies (GAL, in Fig.~\ref{fig:periodic}) are not periodic, but their values peak around 0.4 as a consequence of spurious variability \citep{2023A&A...674A..25H}, which, on the other hand, eases their identification (\citealt{2023A&A...674A..41G}).
Sources with spurious periods originating from scan-angle-dependent signals were not eliminated, but the \texttt{spearman\_g\_ipd} feature can help identify them. Query~\ref{lst:gvd_galaxies} in Appendix~\ref{app:queries} returns 3756 galaxies identified by GVD as variable, with \texttt{abbe\_folded\_mag\_g\_fov}~$<0.1$. 
Since \texttt{spearman\_g\_ipd} in GVD is used as a feature only in the Secondary-source classifier, we extracted its value from the \texttt{spurious\_signal} table, where it is stored as 
\texttt{phot\_g\_corr\_ipd}. 
Figure~\ref{fig:galaxiesipd} shows the normalised cumulative distribution of \texttt{spearman\_g\_ipd}; 3069 
($\sim$82~per~cent) of these have $|$\texttt{spearman\_g\_ipd}$|\!\geq$~0.8, revealing the spurious signal. For reference, a 5\arcsec cross-match of the 3756 galaxies with the Simbad database (\citealt{2000A&AS..143....9W}) returns 1482 known sources, with minimal contamination from 4 stars and 57 QSOs.
Periodic variables can be identified through their folded time series, and consequently through metrics applied to it, as long as their period is correctly estimated and spurious sources are eliminated using \texttt{spearman\_g\_ipd} \citep[see sect.~15.19 in][where this field is named \texttt{phot\_g\_corr\_ipd}]{2026gdr4.reptE..15A}.

Table~\ref{tab:abbe-nonPer} presents the variability types from \texttt{classifier\_best\_class\_name} in the supervised classification table \texttt{vari\_classifier\_result} with the highest ratio of sources having 
\texttt{abbe\_mag\_g\_fov\_left\_pval}~$<0.01$ relative to the total number of sources recovered for that class (see query~\ref{lst:abbePerType} in Appendix~\ref{app:queries}). Non-periodic variable types dominate this list, confirming the usefulness of this p-value.

\begin{table*}
    \caption{Top-10 \texttt{classifier\_best\_class\_name} ordered by the fraction of sources with \texttt{abbe\_mag\_g\_fov\_left\_pval} $<0.01$.} 
    \label{tab:abbe-nonPer}
    \centering
    \begin{tabular}{lrrc}
        \hline\hline  \\[-2.0ex]                 
         \texttt{classifier\_best\_class\_name} & total number & sources with \pv$<0.01$ & fraction \\
        \hline \\ [-2.0ex]
BLAZAR	& 7\,859~~ &	7\,853~~~~~~~~~~~~~~~~~~ &	0.999\\
SN	& 3\,159~~ &	3\,064~~~~~~~~~~~~~~~~~~ &	0.970\\
AGN	& 2\,296\,618~~	&	2\,226\,614~~~~~~~~~~~~~~~~~~ &	0.970\\
N &	29~~	&	27~~~~~~~~~~~~~~~~~~ &	0.931\\
RCB	& 478~~	&	437~~~~~~~~~~~~~~~~~~	& 0.914\\
MICROLENSING &	3\,837~~	&	3\,353~~~~~~~~~~~~~~~~~~ &	0.874\\
SDOR	& 41~~	&	33~~~~~~~~~~~~~~~~~~	& 0.805\\
SYST	& 821~~	&	518~~~~~~~~~~~~~~~~~~ &	0.631\\
RS	& 22\,465~~	&	13\,410~~~~~~~~~~~~~~~~~~ &	0.597\\
SOLARLIKE (spots and/or flares) &	6\,758\,593~~	&	3\,837\,198~~~~~~~~~~~~~~~~~~	& 0.568\\
        \hline \\ [-2.0ex]
    \end{tabular}
    \tablefoot{Class labels include blazars (BLAZAR), supernovae (SN), active galactic nuclei (AGN), novae (N), R~Coronae Borealis stars (RCB), microlensing events (MICROLENSING), S~Doradus stars (SDOR), symbiotic stars (SYST), RS Canum Venaticorum types (RS), and solar-like stars showing rotational modulation and/or flares (SOLARLIKE).}
\end{table*}

\subsection{Detection rate  \label{ssec:detrate} }
\begin{figure}
\centering
\includegraphics[width=\hsize]{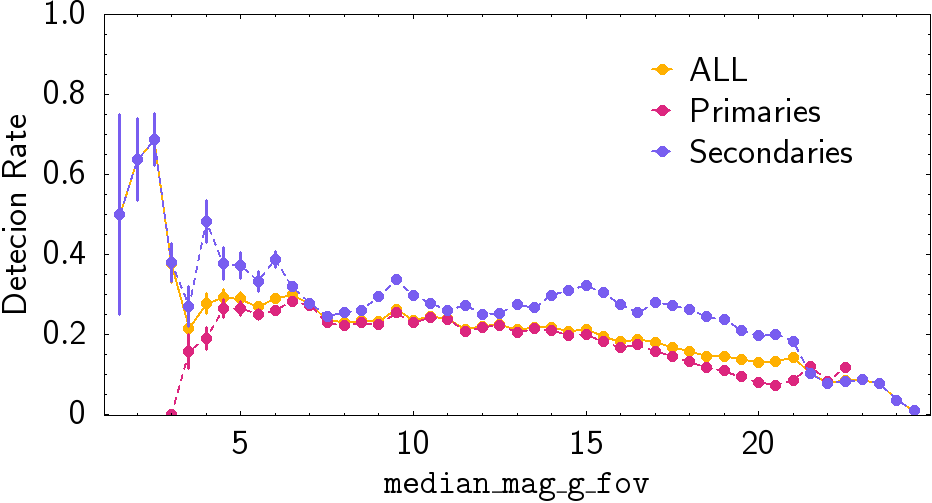}
 \caption{Variability detection rate, per 0.5 \g-magnitude bin, for P, S, and all sources, along with the corresponding uncertainties.}
 \label{fig:detratio-mag}
\end{figure}

The detection rate $r$, defined as the number of sources with \texttt{gvd\_probability}~$\ge 0.5$ divided by the total number of sources~$n$, was studied for biases as a function of source magnitude, sky distribution, and position in the colour–absolute-magnitude diagram.
 Fig.~\ref{fig:detratio-mag} presents the detection rate per magnitude for P, S, and all sources. The detection rate is high at the bright end; however, the associated uncertainties, estimated using the normal approximation to the binomial proportion, $\sqrt{r (1-r)/n}$, 
are large due to the small number of sources in that regime. Overall, the detection rate decreases towards fainter magnitudes, and Secondary sources show higher detection rate values.

\begin{figure}
\centering
\includegraphics[width=\hsize]{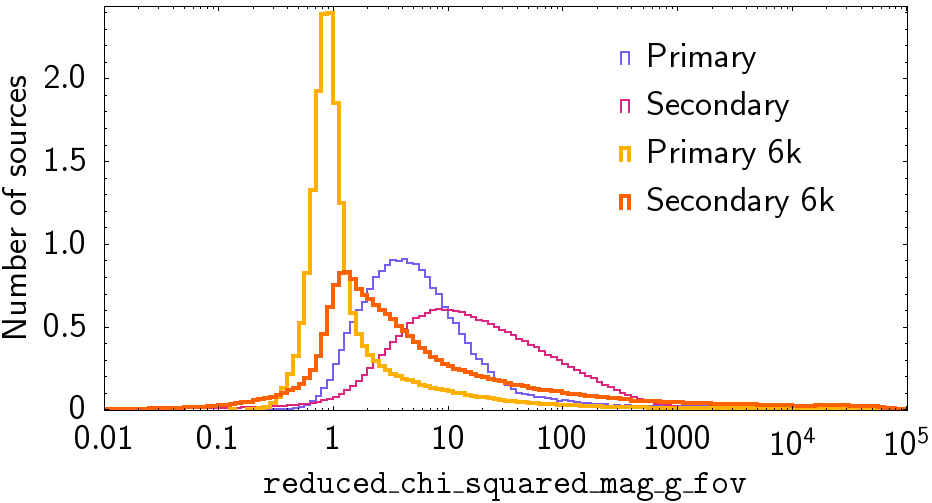}
 \caption{Area-normalised distribution of the reduced chi-squared values of the P and S sources in the HEALPix pixel with the highest detection rate, together with the same distribution for sources from the random 6k~training catalogues. This region corresponds to a crowded field close to the Galactic Centre and consists almost entirely of Secondary sources. }
 \label{fig:healpix}
\end{figure}

\begin{figure}
\centering
\includegraphics[width=\hsize]{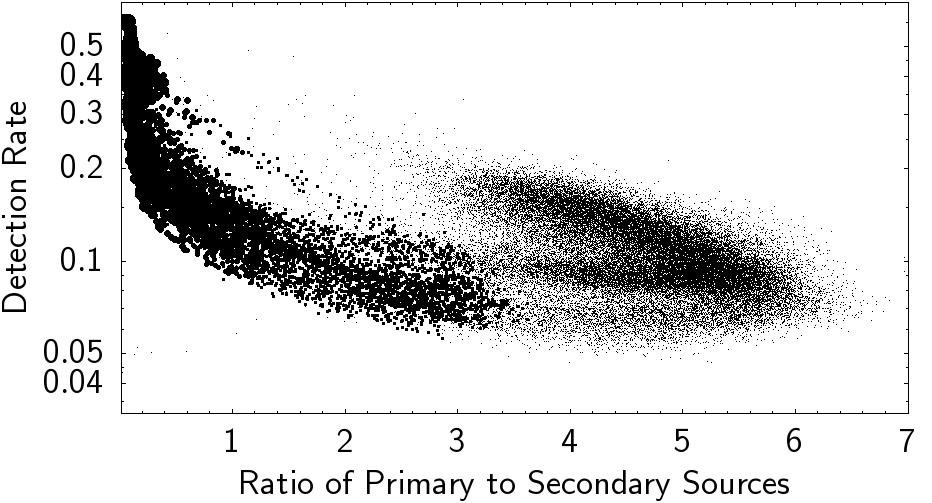}
 \caption{Detection rate versus the ratio of the number of P to S sources. The size of each point is proportional to the number of sources per order-6 HEALPix pixel. 
 }
 \label{fig:detratiovsPsRatio}
\end{figure}

Biases in sky location were estimated by computing the detection rate in 49\,152 Hierarchical Equal Area isoLatitude Pixelisation pixels \citep[order-6 HEALPix, with a resolution of $\sim$0.9 square degrees;][]{2002ASPC..281..107G}. As shown in fig.~\textcolor{red}{15.8} of \citet{2026gdr4.reptE..15A}, there are a few regions with large detection rates. Figure~\ref{fig:healpix} shows the area-normalised distribution of reduced chi-squared values for sources in the HEALPix pixel with the highest detection rate, together with the same distribution for sources from the 6k~catalogues. The magnitude range of the 6k catalogues was limited to $12<G<19$~mag to match that of the HEALPix pixel in question. This HEALPix pixel is located in a dense region close to the Galactic Centre and contains 1.26~million objects, of which only $\sim$62 thousand are Primary sources. As shown in the figure, the values follow a different distribution, skewed towards larger values than in our random 6k~training catalogues. This shift is consistent with the large number of variables detected: about $\sim$82 per cent of the Primary sources and $\sim$54 per cent of the Secondary sources in this pixel have been classified as variable. Generally, all high-detection-rate areas are located in crowded fields, such as the Galactic Centre and the Magellanic Clouds, where Secondary sources outnumber Primary sources. This is illustrated in Fig.~\ref{fig:detratiovsPsRatio}, where the detection rate is plotted against the ratio of the number of Primary to Secondary sources, with point size proportional to the total number of sources (or density) per HEALPix pixel. The  smallest ratios of Primary to Secondary sources have the largest detection rates and the marker size reveals that these correspond to the most crowded regions. The increased number of Secondary sources reflects the degradation of the photometric quality causing an increment of spurious variability detections, which are most evident in the densest locations in the sky. 

The detection rate was validated as a function of position in the colour-magnitude and colour-absolute-magnitude diagrams (CMD and CaMD, respectively). We extracted a sample of 15~million random sources with quality cuts on astrometry (for CaMD only) and photometry, as shown in query~\ref{lst:rndGVD} in Appendix~\ref{app:queries}. To compute the detection rate, we divided the CaMD into a $250\times250$ pixel grid and calculated the detection rate for each pixel. The detection rate was based on the \texttt{gvd\_probability} value rather than \texttt{phot\_variable\_flag}, since the latter includes lower-score variables from SVD modules. Pixels containing fewer than five~sources were removed, as the detection rate is poorly estimated for such small numbers.

\begin{figure}
\centering
\includegraphics[width=\hsize]{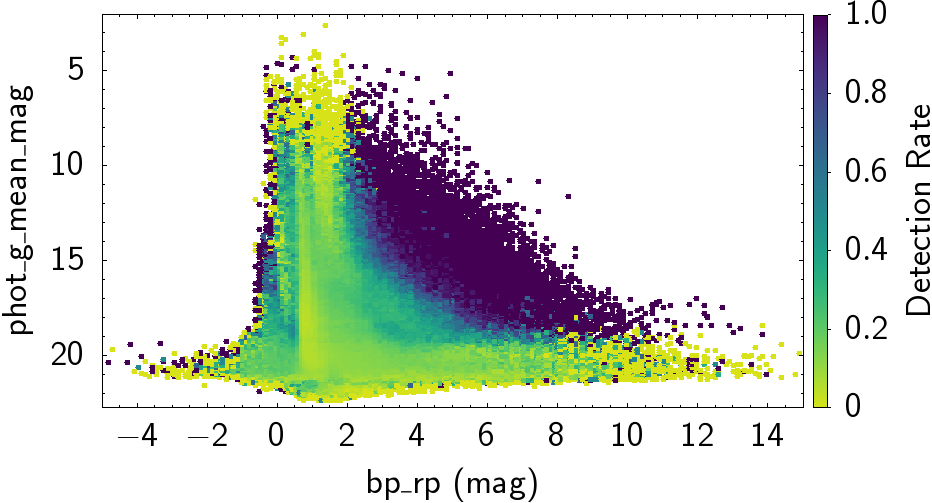}
 \caption{Colour-magnitude diagram with the detection rate colour-coded as indicated in the legend.}
 \label{fig:cmdDetRatio}
\end{figure}

\begin{figure}
\centering
\includegraphics[width=\hsize]{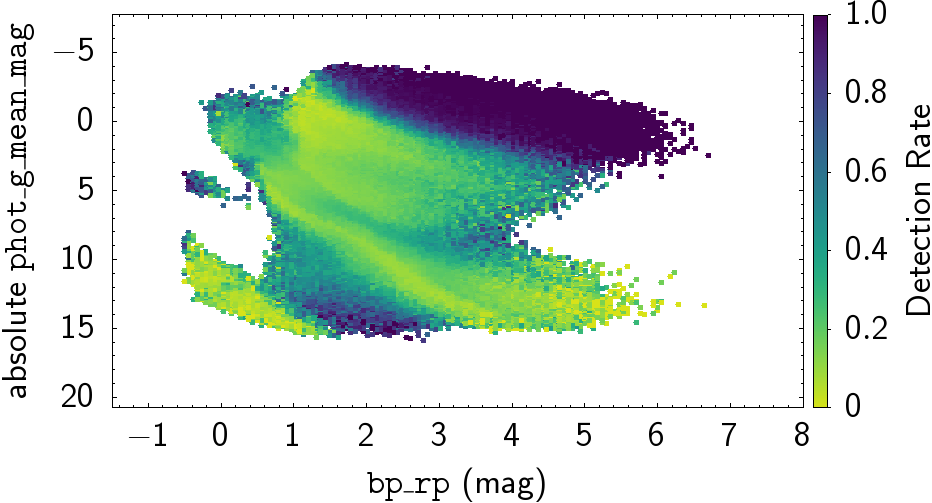}
 \caption{Colour-absolute-magnitude diagram with the detection rate colour-coded as indicated in the legend.}
 \label{fig:camdDetRatio}
\end{figure}

Figures~\ref{fig:cmdDetRatio} and \ref{fig:camdDetRatio} show CMD and CaMD regions with a high detection rate in darker colours. 
The most prominent feature is a region of high detection rate where LPVs are found. Another area with elevated detection rates lies between the main sequence and the white dwarf region, where we find binaries composed of a main-sequence star and a white dwarf, which may also have a cataclysmic nature. Indeed, these two classes are among the most populous in \gdr4, with the corresponding tables containing $\sim$2.4~million eclipsing binaries and $\sim$4.4~million LPVs. Other notable regions of increased detection rate include the extreme horizontal branch, where subdwarfs are located; the top of the main sequence, where RR~Lyrae stars are found; and the red part of the lower main sequence, populated by flare stars (e.g., UV~Ceti) and other eruptive variables (such as T~Tauri stars and young stellar objects).

\subsection{Validation\label{ssec:validation}}
The updated version of the cross-match table \citep{DR3-DPACP-177} contains about 14~million sources, mostly variable sources of various types, with a small fraction of constant sources. We used this data set to validate the results of our pipeline, excluding 10\,719 sources whose variability flag is set to \texttt{NOT\_AVAILABLE} because they have fewer than five clean transits 
in the \g band.

The distribution of \texttt{phot\_variable\_flag} for the cross-matched sources is presented in Table~\ref{tab:xm_flags}. Table~\ref{tab:xm_cst} presents the top-5 classes contributing to the \texttt{NON\_VARIABLE} flag. In the cross-match catalogue \citep{DR3-DPACP-177}, there are $\sim$875~thousand sources with \texttt{primary\_var\_type} corresponding to constant objects (CST), of which $\sim$777~thousand are identified as \texttt{NON\_VARIABLE}; CST is by far the top contributor of Table~\ref{tab:xm_cst}.
The \gaia~DR3 composite class \texttt{DSCT|GDOR|SXPHE}, according to \citet{2019A&A...625A..97R}, is dominated by low-amplitude candidates that are expected to be significantly contaminated. The rotational modulation (ROT) sources are part of \gaia~DR3 and were identified as variable by the corresponding SVD module \citep{2023A&A...674A..20D}. The \texttt{OMIT} class consists of various variability labels that are too generic, uncertain, or outside the scope of \gaia variability detection \citep{DR3-DPACP-177}. Finally, the eclipsing binaries (ECL) set as \texttt{NON\_VARIABLE} are among the low-amplitude ECL sources, constituting 0.44~per~cent of all eclipsing binaries in the cross-match.

\begin{figure}
\centering
\includegraphics[width=\hsize]{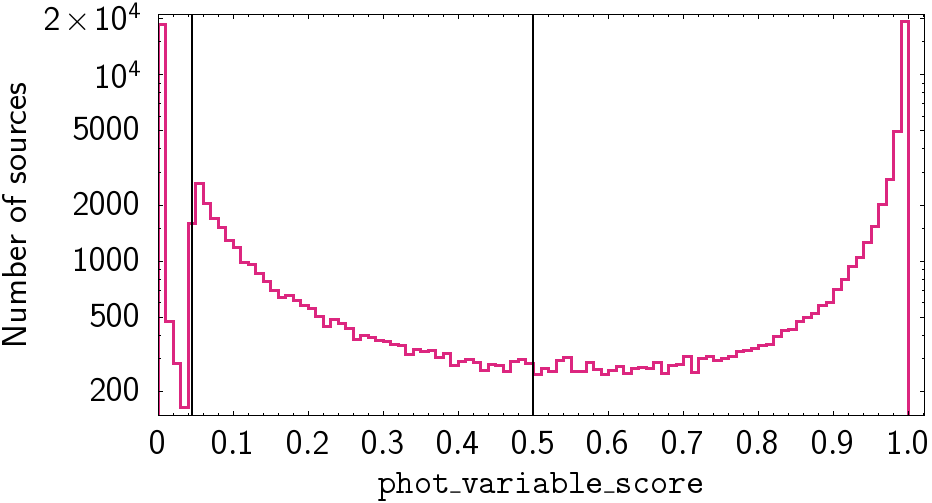}
 \caption{Distribution of the GVD uncalibrated posterior probability \texttt{phot\_variable\_score} for sources in the cross-match catalogue \citep{DR3-DPACP-177} with \texttt{primary\_var\_type} equal to CST, but tagged as \texttt{POSSIBLE} or \texttt{VARIABLE} in \texttt{phot\_variable\_flag}. The vertical lines mark the threshold values of 0.045 and 0.5, corresponding to the lower bounds of the \texttt{POSSIBLE} and \texttt{VARIABLE} categories, respectively.
 }
 \label{fig:gvd_cst_proba}
\end{figure}

We expect that a fraction of sources identified as CST in the literature will not be found constant in \gaia. 
In fact, $\sim$100~thousand CST sources from cross-match catalogue have been set as \texttt{POSSIBLE} (29~per~cent) or \texttt{VARIABLE} (71~per~cent) in \gdr4.
About 30-per-cent of the \texttt{VARIABLE} sources have \texttt{gvd\_probability}~$<0.5$, indicating that SVD assigned this flag, specifically by the module for solar-like stars showing rotational modulation and/or flares (\texttt{SOLARLIKE}) and the one for short timescale variables (\texttt{S}).
Figure~\ref{fig:gvd_cst_proba} presents the distribution of \texttt{phot\_variable\_score} (or \texttt{gvd\_probability}) for these CST sources.
A small number of CST sources flagged as \texttt{VARIABLE} ($\sim$3.2k) are associated with more than one class in the literature. A fraction of them ($\sim$12~per~cent) have \texttt{|spearman\_g\_ipd|}~$>0.8$, indicating possible spurious variability. Of the remaining sources, $\sim$37~thousand CST sources tagged as \texttt{VARIABLE} do not have a class assigned by the supervised classification. 
Among other reasons for CST sources to be associated with the \texttt{VARIABLE} flag, different photometric systems, cadence, and photometric quality contribute to these discrepancies. Also, some sources may be quiescent during the time span covered by other surveys, and exhibit variability at epochs covered by \gaia. Finally, the cross-match and other algorithms, both from \gaia and other surveys, are susceptible to misidentifications.

\begin{figure}
\centering
\includegraphics[width=\hsize]{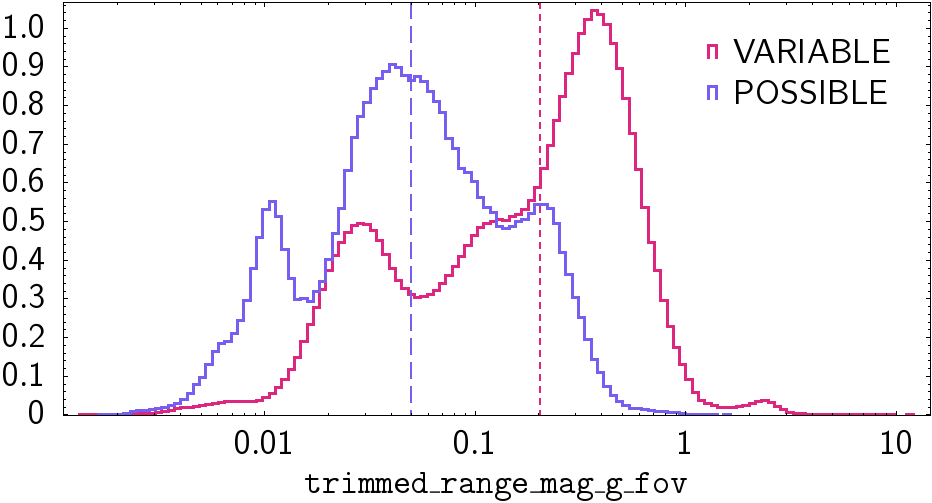}
 \caption{Area-normalised distribution of \texttt{trimmed\_range\_mag\_g\_fov} for cross-matched sources flagged as  \texttt{POSSIBLE} and \texttt{VARIABLE}. The vertical dashed lines indicate the median values of each flag.}
 \label{fig:trimmedRange}
\end{figure}

There are about 400~thousand \texttt{POSSIBLE} sources spanning various classes; the largest population is long period variables (LPV) at 17~per~cent, followed by rotating stars with spots (ROT) at 12~per~cent (see Table~\ref{tab:xm_possi} for the top-5 classes). Figure~\ref{fig:trimmedRange} presents the area-normalised distribution of \texttt{trimmed\_range\_mag\_g\_fov} for sources flagged as \texttt{POSSIBLE} or \texttt{VARIABLE}. The \texttt{trimmed\_range\_mag\_g\_fov} is an indicator of variability amplitude; as shown in the figure, \texttt{POSSIBLE} sources tend to have smaller amplitudes, with a median of 0.05 mag, while \texttt{VARIABLE} sources have a median of 0.20 mag.

We intentionally did not remove sources suspected of spurious variability, as this facilitates the selection of galaxies during classification, and because the presence of a spurious signal does not exclude a source from also being genuinely variable. Counting sources with \texttt{|spearman\_g\_ipd|}$\,\geq$\,0.8, there are $\sim$37~million (13~per~cent) flagged \texttt{VARIABLE} and $\sim$2~million ($\sim$2~per~cent) flagged \texttt{POSSIBLE}. Among the \texttt{VARIABLE} sources with a spurious signal, about $\sim$3~million have a \texttt{phot\_variable\_best\_class} assigned. Table~\ref{tab:xm_spur_clas} presents the top-5 classes with a spurious signal, generated using query~\ref{lst:spurious} in Appendix~\ref{app:queries}. The top-2 classes are assigned by SVD, followed by galaxies.   
The remaining $\sim$34~million sources, which do not have a \texttt{phot\_variable\_best\_class} assigned, could be spurious variable sources and should be treated with caution.

\begin{table}
    \caption{Distribution of  \texttt{phot\_variable\_flag} for the sources in the cross-match catalogue \citep[][DR4 version in CDS]{DR3-DPACP-177}. }
    \label{tab:xm_flags}
    \centering
    \begin{tabular}{lrrc}
        \hline\hline  \\[-2.0ex]    \texttt{phot\_variable\_flag} & number of sources & fraction\\
        \hline \\ [-2.0ex]
         \texttt{VARIABLE} & 12\,298\,683~~~~~~ &	0.85~~ \\ \texttt{NON\_VARIABLE} & 1\,843\,920~~~~~~	& 0.13~~ 	\\
         \texttt{POSSIBLE} &	400\,447~~~~~~	& 0.03~~ \\
         \texttt{NOT\_AVAILABLE} & 10\,719~~~~~~	& 0.00~~ \\
        \hline \\ [-2.0ex]
    \end{tabular}
\end{table}

\begin{table}
    \caption{Top-5 \texttt{primary\_var\_type} labels in \citet{DR3-DPACP-177} for the sources in the cross-match catalogue that were identified as \texttt{NON\_VARIABLE}. }
    \label{tab:xm_cst}
    \centering
    \begin{tabular}{lrrc}
        \hline\hline  \\[-2.0ex]    \texttt{primary\_var\_type} & number of sources & fraction\\
        \hline \\ [-2.0ex]
\texttt{CST}	& 776\,523~~~~~~~~~	& 0.42~~ 	\\
\texttt{DSCT|GDOR|SXPHE} &	203\,481~~~~~~~~~ & 0.11~~ 	\\
\texttt{ROT}	& 186\,247~~~~~~~~~ & 0.10~~	\\
\texttt{OMIT} &	160\,639~~~~~~~~~ & 0.09~~ 	\\
\texttt{ECL}	 & 83\,509~~~~~~~~~ & 0.05~~	\\
        \hline \\ [-2.0ex]
    \end{tabular}
    \tablefoot{Class labels include constant objects (CST), $\delta$~Scuti or $\gamma$~Doradus or SX\,Phoenicis stars (DSCT\,|\,GDOR|SXPHE), rotating stars with spots (ROT), eclipsing binaries (ECL), and omitted generic labels (OMIT). }
\end{table}

\begin{table}
    \caption{Top-5 \texttt{primary\_var\_type} labels in \citet{DR3-DPACP-177} for the sources in the cross-match catalogue that were identified as \texttt{POSSIBLE}.}
    \label{tab:xm_possi}
    \centering
    \begin{tabular}{lrrc}
        \hline\hline  \\[-2.0ex]    \texttt{primary\_var\_type} & number of sources & fraction\\
        \hline \\ [-2.0ex]
\texttt{LPV}	& 70\,022~~~~~~~~~	& 0.17~~ 	\\
\texttt{ROT} &	49\,184~~~~~~~~~ & 0.12~~ 	\\
\texttt{L}	& 46\,507~~~~~~~~~ & 0.12~~	\\
\texttt{DSCT} &	45\,692~~~~~~~~~ & 0.11~~ 	\\
\texttt{ECL}	 & 37\,883~~~~~~~~~ & 0.09~~	\\
        \hline \\ [-2.0ex]
    \end{tabular}
    \tablefoot{Class labels include long period variables (LPV), rotating stars with spots (ROT), long timescale variables (L), $\delta$~Scuti stars (DSCT), and eclipsing binaries (ECL).}
\end{table}

\begin{table}
    \caption{Top-5 \texttt{phot\_variable\_best\_class} labels for the sources with possible spurious signal, identified as \texttt{VARIABLE} and classified by the supervised classification module. }
    \label{tab:xm_spur_clas}
    \centering
    \begin{tabular}{lrrc}
        \hline\hline  \\[-2.0ex]    
        {\small \texttt{phot\_variable\_best\_class}} & number of sources & fraction\\
        \hline \\ [-2.0ex]
\texttt{SOLARLIKE}	& 1\,187\,787~~~~~~~	& 0.38~~ 	\\
\texttt{S} &	940\,503~~~~~~~ & 0.30~~ 	\\
\texttt{GALAXY}	& 742\,197~~~~~~~ & 0.24~~	\\
\texttt{L} &	153\,643~~~~~~~ & 0.05~~ 	\\
\texttt{LPV}	 & 42\,977~~~~~~~ & 0.01~~	\\
        \hline \\ [-2.0ex]
    \end{tabular}
    \tablefoot{ Class lables include short and long timescale variables (S and L, respectively), galaxies (GALAXY), long period variables (LPV), and solar-like stars showing rotational modulation and/or flares (SOLARLIKE).}

\end{table}

\section{Conclusions\label{sec:conclusions}}
This paper describes the method used for the detection of photometric variability of sources in \gdr4, as implemented in the GVD pipeline. 
Empirical \pvs are derived as a function of magnitude. They are used both to identify non-variable sources for training and as classifier features, among other ones. Compared with the original metrics, they account for magnitude-dependent characteristics that are not captured by the original metrics. Two classifiers are trained, one for Primary and one for Secondary sources, and used to assign each source a probability of being variable.

In Gaia DR4, GVD assigned variability probabilities to about two~billion sources, identifying 278~million sources with
\texttt{gvd\_probability}~$\ge 0.5$ and 114~million sources with $0.045 \le$~\texttt{gvd\_probability}~$<0.5$. For the first time, a GVD table is published in the \gaia archive, \texttt{vari\_gvd\_classifier\_feature}, containing the features used by the GVD classifiers for a dataset of 392~million sources with \texttt{gvd\_probability}~$\ge 0.045$, plus an additional 11~million variables identified by SVD modules, resulting 403~million sources in total. Additionally, GVD assigned the \texttt{phot\_variable\_flag} to 291~million \texttt{VARIABLE} and 112~million \texttt{POSSIBLE} sources.

The ratio of identified \texttt{VARIABLE} sources to the total number of sources was examined for magnitude and spatial biases, as well as with respect to their position in a CaMD. This revealed increased variability detection rates in dense areas close to the Galactic Bulge and the Magellanic Clouds, and in CaMD regions where specific variable types are expected.

The results of GVD with \texttt{gvd\_probability}~$\ge 0.5$ have been used as a basis for both supervised classification \citep{DR4-DPACP-258} and unsupervised representation learning \citep{DR4-DPACP-298}. The outputs of the supervised classification are, in turn, inherited by other downstream modules handling the variability processing of specific types, such as AGN \citep{DR4-DPACP-267}, RR Lyrae stars \citep{DR4-DPACP-274}, Cepheids \citep{DR4-DPACP-275}, and young stellar objects \citep{DR4-DPACP-250} (non-exhaustive list). The \texttt{vari\_gvd\_classifier\_feature} table is also expected to be useful for new, standalone classification efforts by the community, based on the \pvs it provides.

\begin{acknowledgements}
This work presents results from the European Space Agency (ESA) space mission {\it Gaia}. {\it Gaia} data are being processed by the {\it Gaia} Data Processing and Analysis Consortium (DPAC). Funding for the DPAC is provided by national institutions, in particular the institutions participating in the {\it Gaia} Multilateral Agreement (MLA). The {\it Gaia} mission website is \url{https://www.cosmos.esa.int/gaia}. The {\it Gaia} archive website is \url{https://archives.esac.esa.int/gaia}. The detailed list of acknowledgements for the {\it Gaia} mission and data processing can be found in \citet{DR4-DPACP-297} and at \url{https://gea.esac.esa.int/archive/documentation/GDR4/Miscellaneous/sec_acknowl}. Instructions for how to acknowledge the use of {\it Gaia} data are given at \url{https://www.cosmos.esa.int/web/gaia-users/credits}.

This work made use of software from H2O \citep{h2o_platform}, Postgres-XL (\url{https://www.postgres-xl.org}), Java (\url{https://www.oracle.com/java/}), R~\citep{R-citation}, TBase database management system (\url{https://github.com/Tencent/TBase}), and TOPCAT/STILTS \citep{2005ASPC..347...29T}. 
\end{acknowledgements}

\bibliographystyle{aa}
\raggedbottom 
\bibliography{GaiaDR4_GVD}

\begin{appendix}
\nolinenumbers
\onecolumn
\section{Sample ADQL queries\label{app:queries}}
This appendix provides representative ADQL queries used throughout the analysis in this work.
\begin{lstlisting}[caption={Query selecting high-probability GVD sources.},label={lst:gvd_query}]
SELECT 
  source_id
FROM gaiadr4.vari_gvd_classifier_feature 
WHERE 
  gvd_probability>0.5

\end{lstlisting}

\begin{lstlisting}[caption={Query selecting galaxies from supervised classification},  label={lst:gvd_galaxies}]
WITH q AS (
  SELECT 
    gvd.source_id, gvd.abbe_folded_mag_g_fov, gvd.spearman_g_ipd
  FROM gaiadr4.galaxy_candidates AS cl
  JOIN gaiadr4.vari_gvd_classifier_feature AS gvd ON gvd.source_id = cl.source_id
  WHERE 
    gvd.abbe_folded_mag_g_fov<0.1 AND vari_best_class_name = 'GALAXY'
) 
SELECT 
  q.*,ss.phot_g_corr_ipd from q
  JOIN gaiadr4.spurious_signal as ss ON q.source_id=ss.source_id
 
\end{lstlisting}

\begin{lstlisting}[caption={Query getting the average number of observations and time duration and minimum - maximum values of median and trimmed range in G for sources in GVD table.},label={lst:avg}]
SELECT 
  AVG(num_selected_g_fov), AVG(time_duration_g_fov), 
  MIN(trimmed_range_mag_g_fov), MAX(trimmed_range_mag_g_fov),
  MIN(median_mag_g_fov), MAX(median_mag_g_fov)
FROM gaiadr4.vari_summary    
\end{lstlisting}

\begin{lstlisting}[caption={Query the number of sources and the ratio of per variability class for sources with abbe\_mag\_g\_fov\_left\_pval~$<0.01$. },label={lst:abbePerType}]
WITH k AS (
    SELECT 
        cr.classifier_best_class_name,
        COUNT(*) AS n_sources_all
    FROM gaiadr4.vari_classifier_result AS cr
    WHERE classifier_best_class_name is not null
    GROUP BY cr.classifier_best_class_name),
j AS (
    SELECT 
        cr.classifier_best_class_name,
        COUNT(*) AS n_sources
    FROM gaiadr4.vari_classifier_result AS cr
    JOIN gaiadr4.vari_gvd_classifier_feature AS gf
        ON cr.source_id = gf.source_id
    WHERE gf.gvd_probability > 0.5
        AND gf.abbe_mag_g_fov_left_pval > -1
        AND gf.abbe_mag_g_fov_left_pval < 0.01
        AND cr.classifier_best_class_name is not null
    GROUP BY cr.classifier_best_class_name
)
SELECT 
    k.classifier_best_class_name,
    k.n_sources_all,j.n_sources,
    (1.0 * j.n_sources / k.n_sources_all) AS rate
FROM k JOIN j
    ON k.classifier_best_class_name = j.classifier_best_class_name
ORDER BY rate DESC

\end{lstlisting}

\begin{lstlisting}[caption={Query selecting random sources with quality cuts on astrometry and photometry for the CaMD,  while, for the CMD, the astrometric conditions on \texttt{parallax\_over\_error}, \texttt{visibility\_periods\_used}, and \texttt{unreliable\_astrometry} where not used.}, 
                   label={lst:rndGVD}]
SELECT top 15000000 
  gs.source_id,phot_variable_flag,phot_variable_score,phot_g_mean_mag,
  phot_bp_mean_mag,phot_rp_mean_mag, bp_rp, parallax,ra,dec,parallax_over_error,
  b,visibility_periods_used
FROM gaiadr4.gaia_source AS gs
WHERE 
  phot_g_n_obs>4 AND phot_variable_score>-1 AND bp_rp>-10 AND phot_rp_n_obs>5 
  AND phot_bp_n_obs>5 AND parallax_over_error>5 AND visibility_periods_used>20 
  AND unreliable_astrometry = 'false' AND unreliable_g_photometry = 'false' 
  AND random_index BETWEEN 0 AND 179999999
ORDER BY random_index
\end{lstlisting}

\begin{lstlisting}[caption={Query selecting the top-5 variability classes with signs of spurious variability.}, 
 label={lst:spurious}]
SELECT TOP 5
  phot_variable_best_class,COUNT(asf.source_id) AS n_source
FROM user_dr4rc3.all_source_flags AS asf 
JOIN user_dr4rc3.spurious_signal AS ss on asf.source_id=ss.source_id 
WHERE 
  phot_variable_flag = 'VARIABLE'
  AND phot_variable_best_class is not null
  AND abs(phot_g_corr_ipd)>0.8
GROUP BY phot_variable_best_class
ORDER BY n_source desc
\end{lstlisting}

\newpage
\section{Plots for all metrics\label{app:plots}}
This appendix presents the distributions of all features used by the classifiers.\\
\begin{figure*}
\centering
\stackinset{c}{-0.3cm}{c}{3cm}{(a)}{} \includegraphics[width=0.45\hsize]{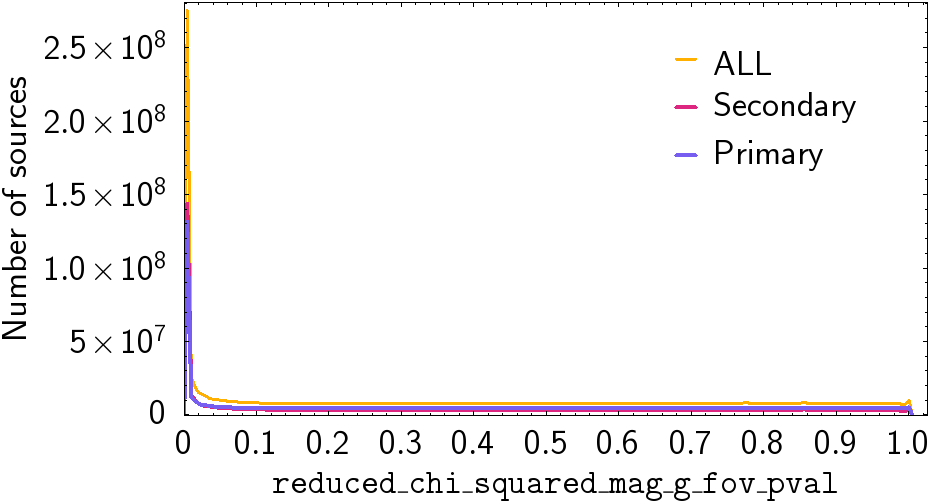}  
\hspace{2mm}
\stackinset{c}{8.8cm}{c}{3cm}{(b)}{} \includegraphics[width=0.45\hsize]{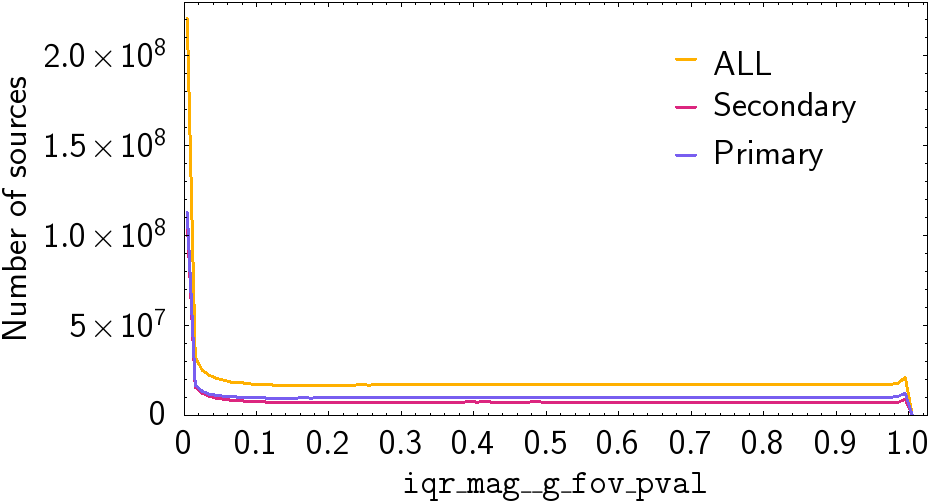}  \\ 
\vspace{4mm}
\stackinset{c}{-0.3cm}{c}{3cm}{(c)}{} \includegraphics[width=0.45\hsize]{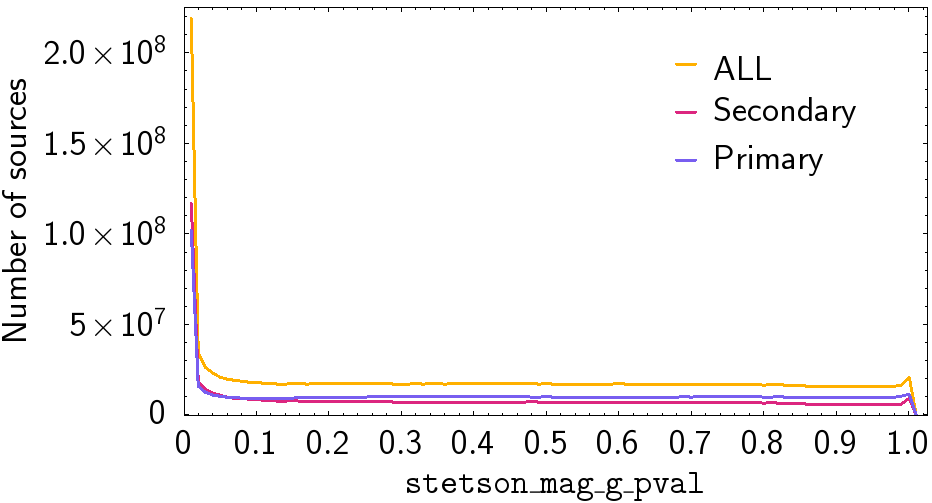}   
\hspace{2mm}
\stackinset{c}{8.8cm}{c}{3cm}{(d)}{} \includegraphics[width=0.45\hsize]{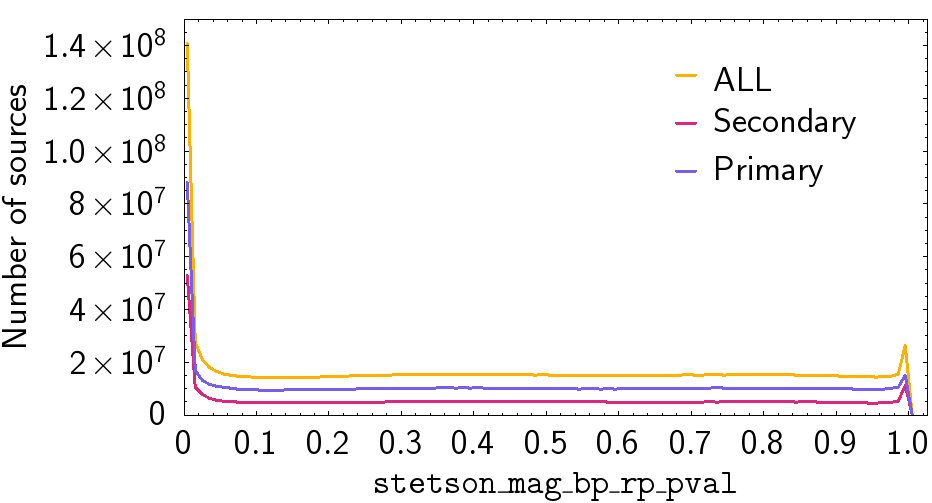}  \\
\vspace{4mm}
\stackinset{c}{-0.3cm}{c}{3cm}{(e)}{} \includegraphics[width=0.45\hsize]{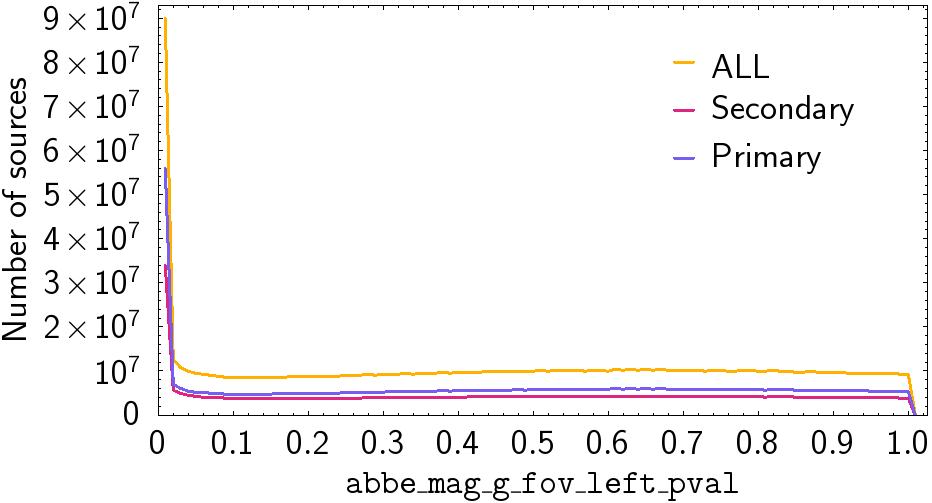}   
\hspace{2mm}
\stackinset{c}{8.8cm}{c}{3cm}{(f)}{} \includegraphics[width=0.45\hsize]{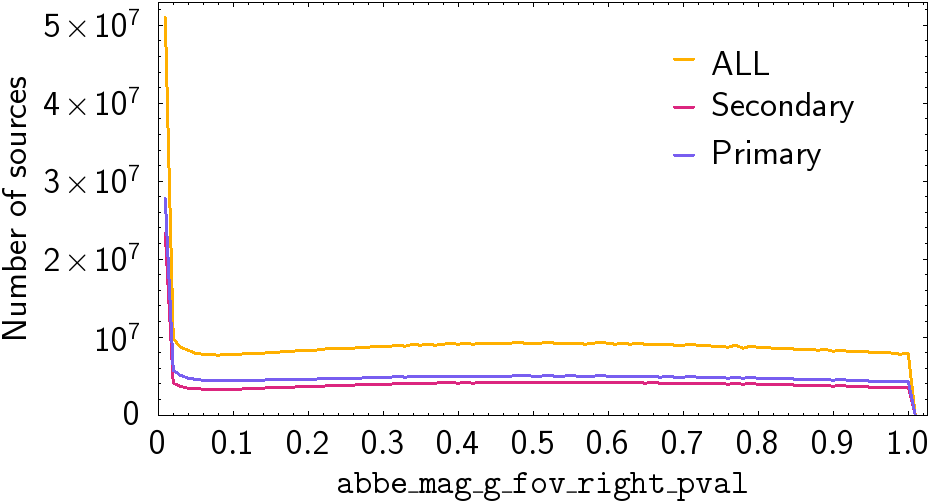}  \\
\vspace{4mm}
\stackinset{c}{-0.3cm}{c}{3cm}{(g)}{} \includegraphics[width=0.45\hsize]{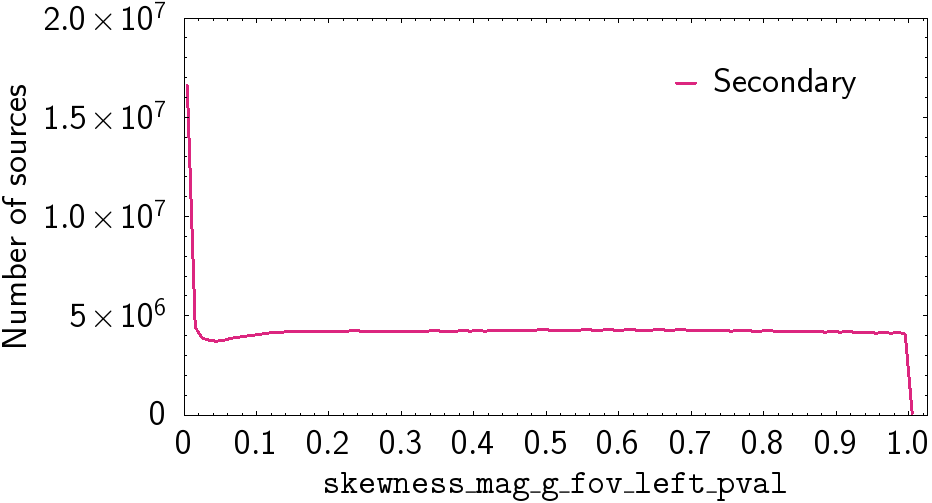}   
\hspace{2mm}
\stackinset{c}{8.8cm}{c}{3cm}{(h)}{} \includegraphics[width=0.45\hsize]{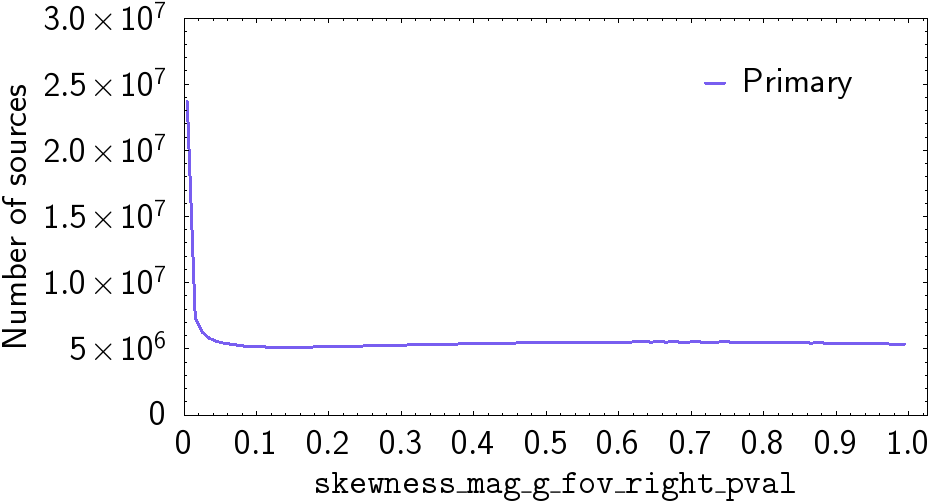}  \\
 \caption{The \pv distributions of different metrics: (a)~\texttt{reduced\_chi\_squared\_mag\_g\_fov\_pval}, (b)~\texttt{iqr\_mag\_g\_fov\_pval},
 (c)~\texttt{stetson\_mag\_g\_fov\_pval}, (d)~\texttt{stetson\_mag\_bp\_rp\_pval}, (e)~\texttt{abbe\_mag\_g\_fov\_left\_pval}, (f)~\texttt{abbe\_mag\_g\_fov\_right\_pval}, (g)~\texttt{skewness\_mag\_g\_fov\_left\_pval}, and (h)~\texttt{skewness\_mag\_g\_fov\_right\_pval} }
 \label{fig:app:plots}
\end{figure*}

\begin{figure*}
\centering
\stackinset{c}{-0.3cm}{c}{3cm}{(a)}{} \includegraphics[width=0.45\hsize]{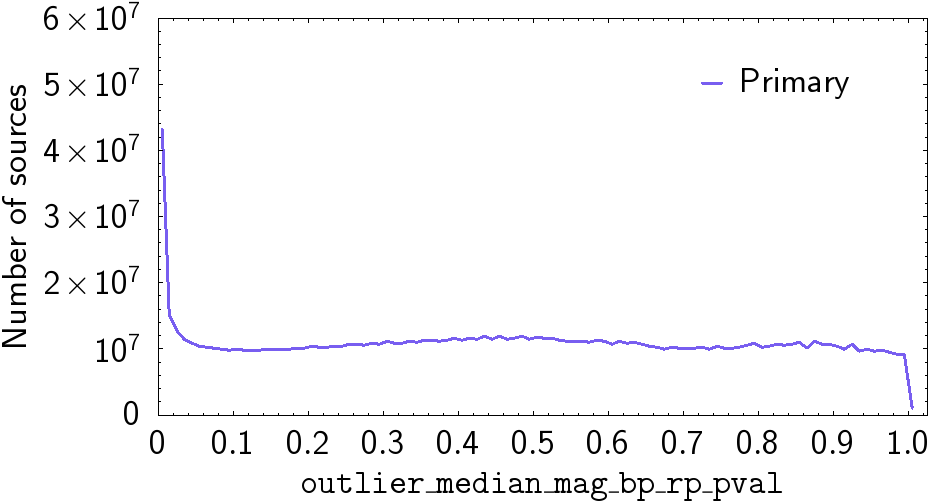}   
\hspace{2mm}
\stackinset{c}{8.8cm}{c}{3cm}{(b}{} \includegraphics[width=0.45\hsize]{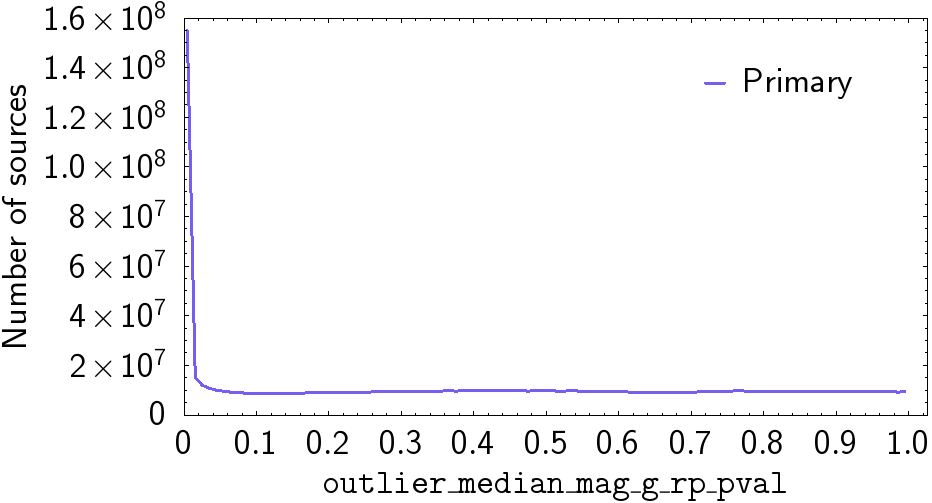}  \\
\vspace{2mm}
\stackinset{c}{-0.3cm}{c}{3cm}{(c)}{} \includegraphics[width=0.45\hsize]{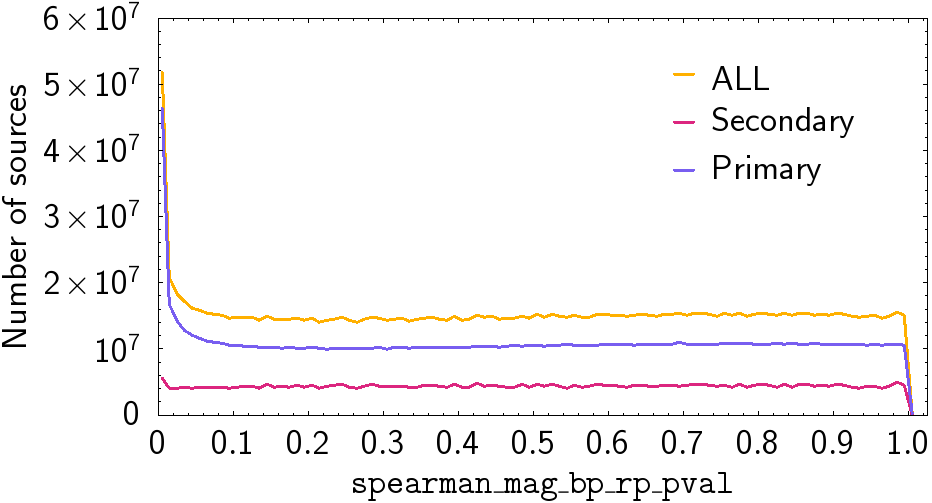}  
\hspace{2mm}
\stackinset{c}{8.8cm}{c}{3cm}{(d}{} \includegraphics[width=0.45\hsize]{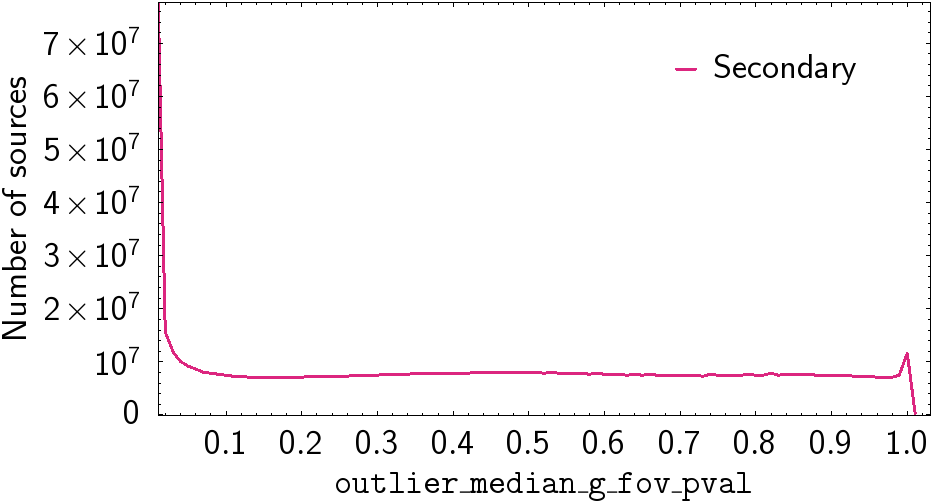}  \\ 
\vspace{4mm}
\stackinset{c}{-0.3cm}{c}{3cm}{(e)}{} \includegraphics[width=0.45\hsize]{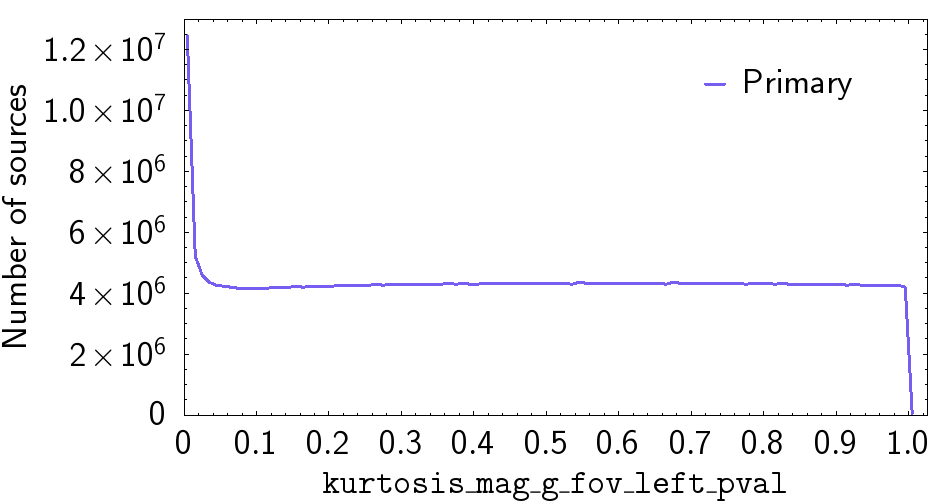}   
\hspace{2mm}
\stackinset{c}{8.8cm}{c}{3cm}{(f)}{} \includegraphics[width=0.45\hsize]{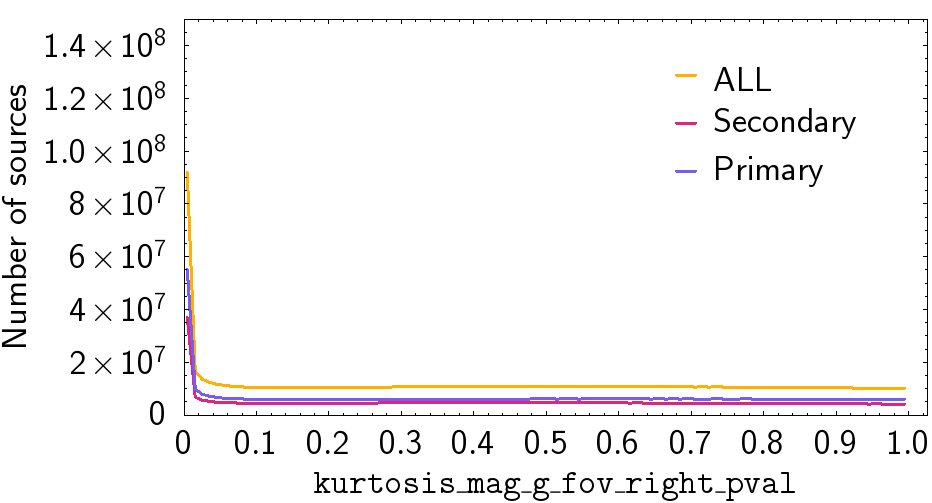}  \\
\vspace{4mm}
\stackinset{c}{-0.3cm}{c}{3cm}{(g)}{} \includegraphics[width=0.45\hsize]{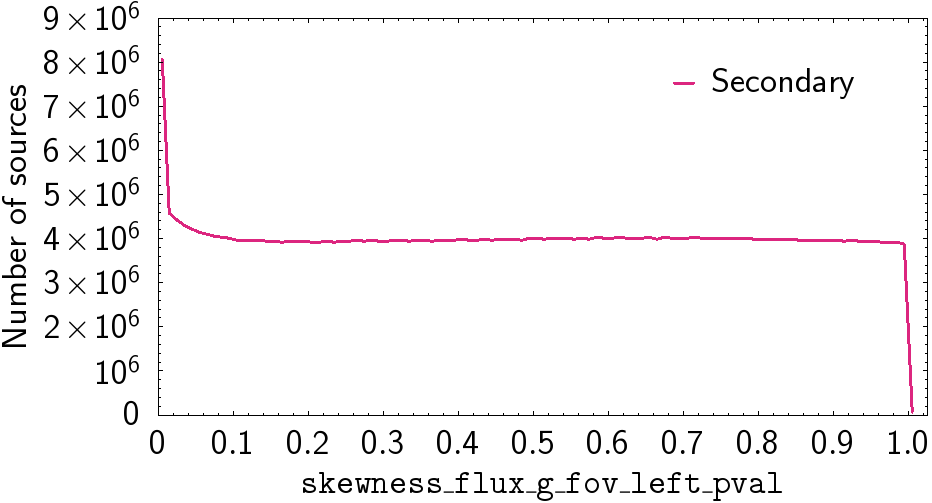}  
\hspace{2mm}
\stackinset{c}{8.8cm}{c}{3cm}{(h)}{} \includegraphics[width=0.45\hsize]{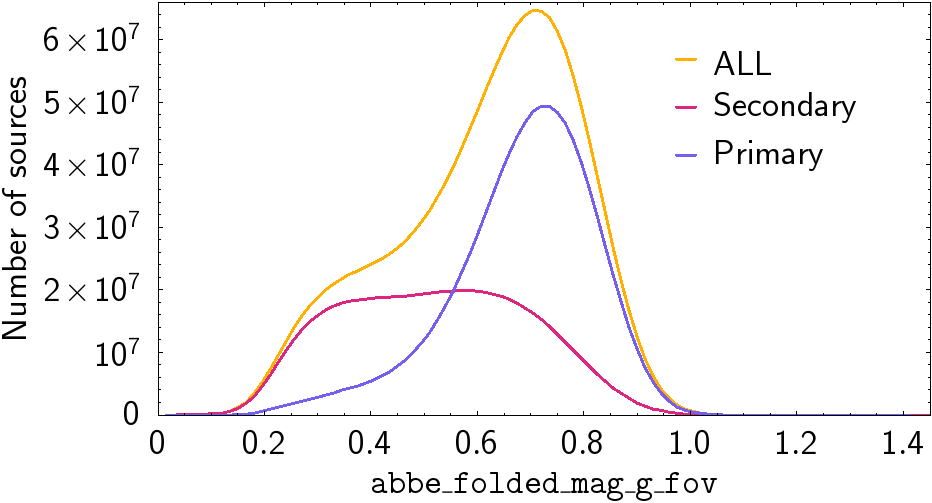}  \\

\caption{Distributions of the following metrics: (a)~\texttt{outlier\_median\_mag\_bp\_rp\_pval}, (b)~\texttt{outlier\_median\_mag\_g\_rp\_pval}, (c)~\texttt{spearman\_mag\_bp\_rp\_pval}, (d)~\texttt{outlier\_median\_mag\_g\_fov\_pval},
 (e)~\texttt{kurtosis\_mag\_g\_fov\_left\_pval}, (f)~\texttt{kurtosis\_mag\_g\_fov\_right\_pval}, (g)~\texttt{skewness\_flux\_g\_fov\_left\_pval}, and (h)~\texttt{abbe\_folded\_mag\_g\_fov}.}
 \label{fig:app:plots_2}
\end{figure*}

\begin{figure*}
\centering
\stackinset{c}{-0.3cm}{c}{3cm}{(a)}{} \includegraphics[width=0.45\hsize]{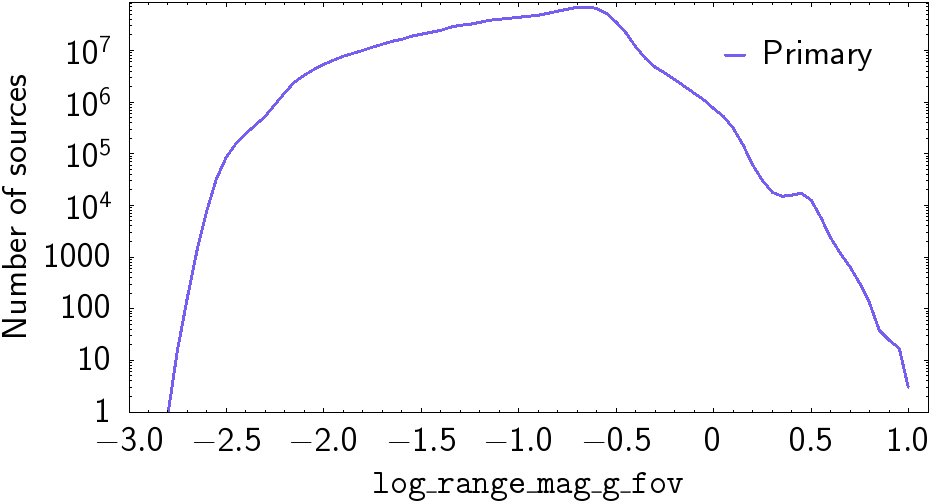}  
\hspace{2mm}
\stackinset{c}{8.8cm}{c}{3cm}{(b)}{} \includegraphics[width=0.45\hsize]{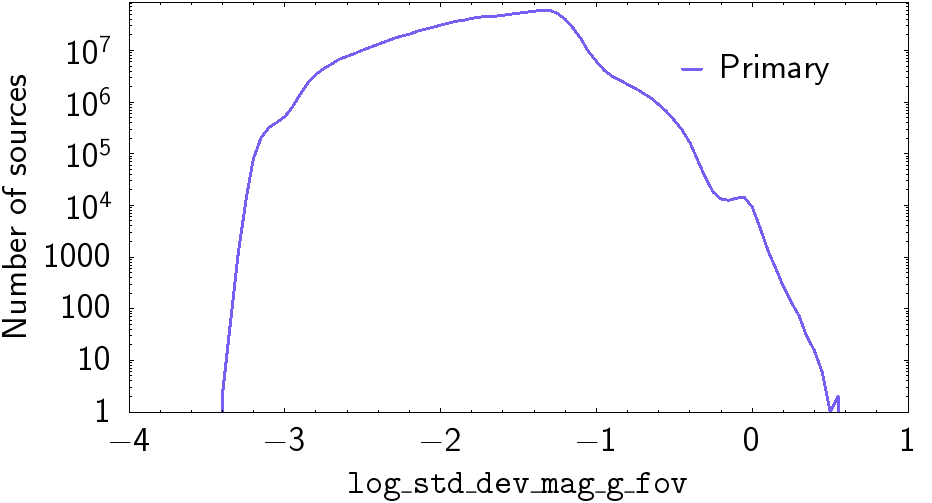}  \\
\vspace{4mm}
\stackinset{c}{-0.3cm}{c}{3cm}{(c)}{} \includegraphics[width=0.45\hsize]{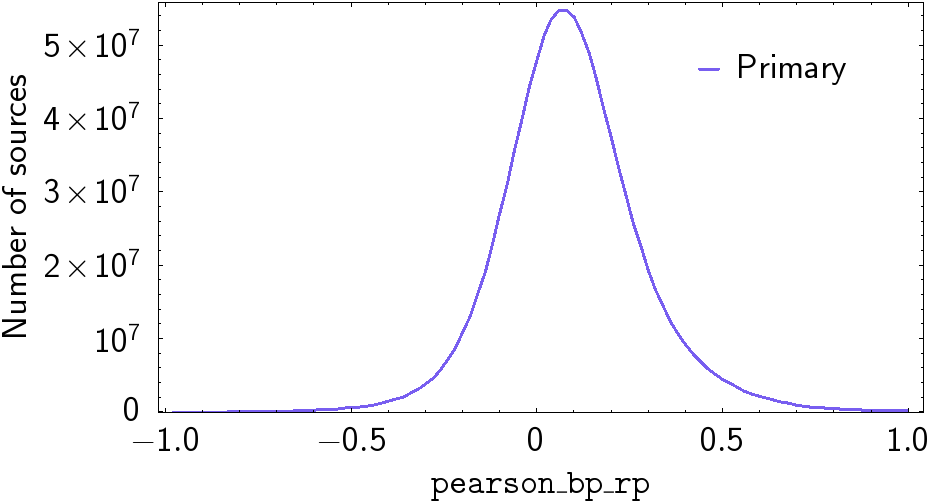}  
\hspace{2mm}
\stackinset{c}{8.8cm}{c}{3cm}{(d)}{} \includegraphics[width=0.45\hsize]{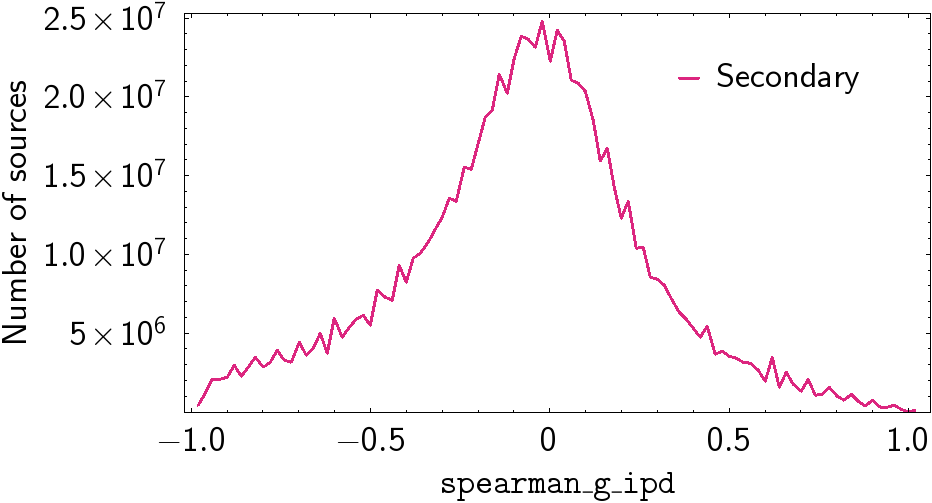}  \\
\vspace{4mm}
\stackinset{c}{-0.3cm}{c}{3cm}{(e)}{} \includegraphics[width=0.45\hsize]{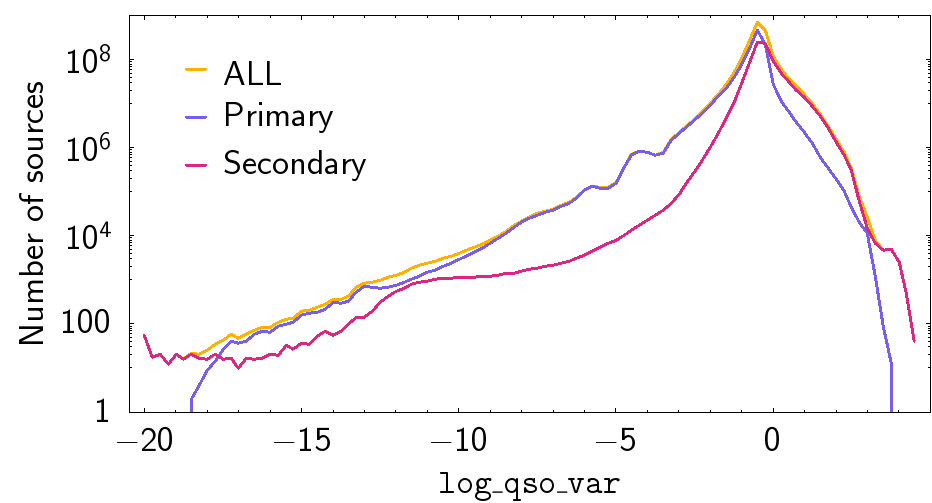}  
\hspace{2mm}
\stackinset{c}{8.8cm}{c}{3cm}{(f)}{} \includegraphics[width=0.45\hsize]{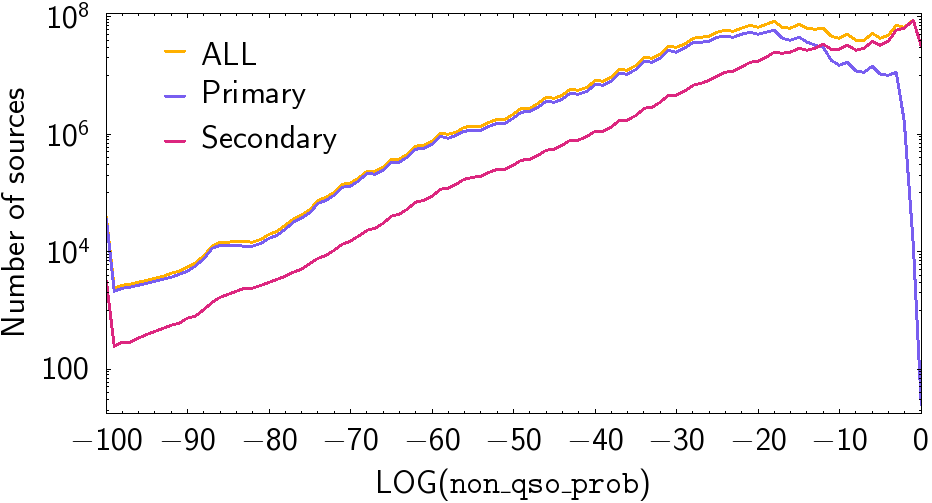}  \\ 
\vspace{4mm}
\stackinset{c}{-0.3cm}{c}{3cm}{(g)}{} \includegraphics[width=0.45\hsize]{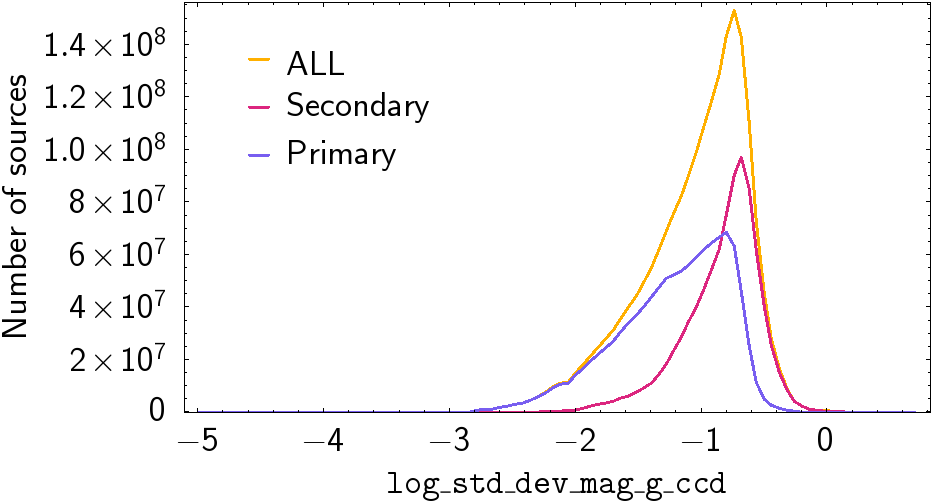}   
\hspace{2mm}
\stackinset{c}{8.8cm}{c}{3cm}{(h)}{} \includegraphics[width=0.45\hsize]{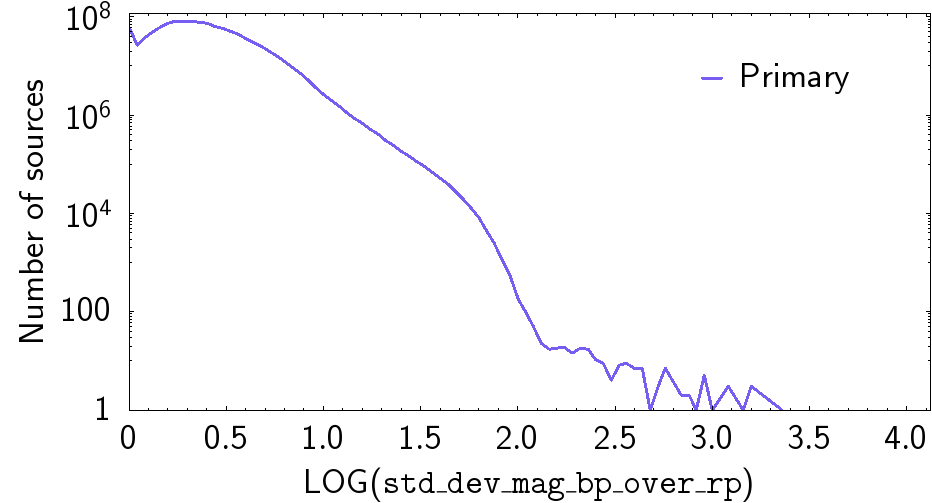}  \\
\vspace{4mm}
\caption{Distribution of the following metrics: (a)~\texttt{log\_range\_mag\_g\_fov}, (b)~\texttt{log\_std\_dev\_mag\_g\_fov}, (c)~\texttt{pearson\_bp\_rp}, (d)~\texttt{spearman\_g\_ipd}, (e)~\texttt{log\_qso\_var}, (f)~the decadic logarithm of \texttt{non\_qso\_prob}, (g)~\texttt{log\_std\_dev\_mag\_g\_ccd}, and (h)~the decadic logarithm of \texttt{std\_dev\_mag\_bp\_over\_rp}.}
 \label{fig:app:plots_3}
\end{figure*}

\end{appendix}
\end{document}